\PassOptionsToPackage{hypertexnames=false}{hyperref}
\documentclass[pdflatex,iicol,sn-mathphys-num]{sn-jnl}

\usepackage{graphicx,xcolor}
\usepackage{amsmath,amssymb,mathtools}
\usepackage{array,booktabs}
\usepackage{url}
\usepackage[figure*]{hypcap}
\hypersetup{pdftitle={Beyond Kerr--AdS: Exact local vacuum solutions in four-dimensional quadratic teleparallel gravity},
  pdfauthor={Mushtaq Ahmad},pdfkeywords={teleparallel gravity, rotating black holes, Kerr--AdS, curvature invariants},
  colorlinks=true,linkcolor={blue!45!black},citecolor={blue!45!black},urlcolor={blue!45!black}}
\theoremstyle{thmstyleone}
\newtheorem{theorem}{Theorem}
\allowdisplaybreaks[1]
\newcommand{\panelref}[2]{\hyperref[fig:#1]{Fig.~\ref*{fig:#1}#2}}
\begin{document}

\title[Beyond Kerr--AdS: Exact local vacuum solutions]{Beyond Kerr--AdS: Exact local vacuum solutions in four-dimensional quadratic teleparallel gravity}
\author*[1,2]{\fnm{Mushtaq} \sur{Ahmad}}\email{mushtaq.sial@nu.edu.pk}
\affil*[1]{\orgname{National University of Computer and Emerging Sciences},
\orgaddress{\street{FAST House, Rohtas Road, G-9/4}, \city{Islamabad}, \postcode{44000}, \country{Pakistan}}}
\affil[2]{\orgdiv{Center for Theoretical Physics}, \orgname{Khazar University},
\orgaddress{\street{41 Mehseti Street}, \city{Baku}, \postcode{AZ1096}, \country{Azerbaijan}}}

\abstract{In four-dimensional teleparallel gravity with a Lagrangian quadratic in the torsion scalar $\tau$, I construct exact local vacuum solutions near Kerr--anti-de Sitter (Kerr--AdS) and prove a rigidity theorem for a separate class of regular exteriors. At finite spin and sufficiently small quadratic coupling $\alpha$, analytic equatorial data give stationary axisymmetric solutions of the coupled metric and spin equations with $\mathrm d\tau\ne0$. A change in curvature can escape detection by the Ricci scalar alone. For AdS radius $\ell$, horizon radius $r_+=\ell$ and rotation parameter $a=\ell/4$, one profile preserves $R=4\Lambda$ exactly at $r=2\ell$ on the equator, yet $\ell^4(R_{\mu\nu}R^{\mu\nu}-4\Lambda^2)\simeq116.044\,[\epsilon/(1+2\epsilon)]^2$, where $\epsilon=\alpha/\ell^2$. I also construct a Kerr--AdS coframe and flat connection with $\tau=0$ near these parameters and for sufficiently small $|a|/\ell$ at fixed $r_+/\ell$. This pair extends through the future horizon and both poles and matches the leading AdS torsion uniformly at infinity. At fixed nonzero reference spin, regular stationary axisymmetric vacua sufficiently close in a weighted torsion norm have $\tau=0$ throughout the exterior if $\alpha\ne0$ and $\tau$ decays uniformly. Whether a smooth matched exterior with varying $\tau$ exists outside these hypotheses remains open.}

\maketitle

\setlength{\abovedisplayskip}{5pt plus 2pt minus 2pt}
\setlength{\belowdisplayskip}{5pt plus 2pt minus 2pt}
\setlength{\abovedisplayshortskip}{0pt plus 2pt}
\setlength{\belowdisplayshortskip}{4pt plus 2pt minus 1pt}
\setlength{\jot}{1.5pt}
\renewcommand{\bibfont}{\fontsize{8.6}{10}\selectfont}
\setlength{\bibsep}{2.5pt plus 1pt minus 1.25pt}
\setlength{\dbltextfloatsep}{11pt plus 3pt minus 2pt}

\section{Introduction}\label{sec:intro}

A rotating vacuum in quadratic teleparallel gravity can depart locally from Kerr--anti-de Sitter (Kerr--AdS) even where the Ricci scalar agrees with its Kerr--AdS value. Can this departure persist in a regular black hole exterior? I construct local solutions at finite spin and show that a separate family of regular rotating references has a neighborhood in which the torsion scalar must vanish. The distinction turns on the connection and its behavior at the horizon, the axis and infinity.

At fixed $\Lambda<0$, changing the Kerr--AdS mass or spin preserves $R_{\mu\nu}=\Lambda g_{\mu\nu}$~\cite{gibbons}. Both $R$ and $R_{\mu\nu}R^{\mu\nu}$ therefore test whether a metric lies outside this family. In covariant teleparallel gravity a real coframe fixes the metric, while the coframe and a flat metric-compatible spin connection together determine the torsion~\cite{krssak,covariant}. With coframe determinant $e$ and torsion scalar $\tau=-T$, the action is
\begin{equation}
\begin{gathered}
S=\frac{1}{16\pi G}\int \mathrm d^4x\,e\,F(\tau),\\
 F(\tau)=\tau+\alpha\tau^2-2\Lambda,\qquad \ell^2=-3/\Lambda.
\end{gathered}\label{eq:action}
\end{equation}
At $\alpha=0$ many teleparallel connections give the same Einstein metric. A joint Lorentz transformation of coframe and connection preserves the spacetime torsion. Rotating the coframe alone can change it, a freedom used for Schwarzschild--de Sitter vacua~\cite{tamanini}. For $\alpha\ne0$, varying the flat connection imposes the antisymmetric coframe equations~\cite{hohmannspin}. These spin equations constrain even $s=\tau|_{\alpha=0}$ in a smooth family approaching Kerr--AdS.

In three dimensions Camci obtained radial first integrals for rotating metrics in $f(R)$ gravity~\cite{camci}. The rotating Ba\~nados--Teitelboim--Zanelli black hole~\cite{btz} has a teleparallel counterpart with constant scalar~\cite{btztele}. In four dimensions, angular integration can hide a pointwise constraint even for a radial angular velocity. Perturbative studies of spherical vacua found corrections to the metric~\cite{debenpert}, photon sphere and perihelion shift~\cite{bahphoton}.

For rotating vacua, J\"arv \textit{et al.} solved the antisymmetric equations under a metric restriction excluding Kerr and left the symmetric equations open~\cite{jarv}. Bahamonde \textit{et al.} derived the axial spin equation and solved it for slowly rotating Kerr~\cite{axial}. At finite spin, a kernel of the spin matrix supplies a possible direction for the scalar gradient. The scalar computed from the pair must still satisfy that restriction.

Theorem~\ref{s5:varyingseedtheorem} solves both sets of nonlinear equations near an equatorial segment. Analyticity in $\alpha$ at fixed spin avoids any expansion in rotation. To measure the curvature response, define
\begin{equation}
\begin{gathered}
\mathcal K^\mu{}_\nu=G^\mu{}_\nu+\Lambda\delta^\mu{}_\nu,\\
 \mathcal D[g]=\sum_{j=1}^{4}\left[\ell^{2j}\operatorname{tr}(\mathcal K^j)\right]^2.
\end{gathered}\label{eq:diagnostic}
\end{equation}
Aksteiner and B\"ackdahl constructed local gauge invariants sensitive to Ricci-flat Kerr parameter variations~\cite{aksteiner}. Here $\mathcal K$ vanishes for every Kerr--AdS metric, so $\mathcal D>0$ excludes the entire family at fixed $\ell$. A zero at one event alone does not determine the geometry.

Earlier constructions include zero-scalar Kerr tetrads~\cite{kerr}, geodesic Kerr--Schild tetrads on flat backgrounds~\cite{frob} and constant-scalar rotating (anti-)de Sitter tetrads~\cite{nashed,nashedds}. Some rotating vacua relate the coupling to $\Lambda$~\cite{vacrot}. Charged solutions with locally flat horizons~\cite{awadcharged,azregcharged} have different matter and boundary data. Even in spherical symmetry a choice of tetrad can obstruct a smooth horizon~\cite{debenhorizon}.

Theorem~\ref{s5:globalKerrcontrol} constructs one pair regular at the future horizon and both poles with the leading torsion of a specified AdS reference. Theorems~\ref{s6:rankthm} and \ref{s6:stabilitythm} relate its pointwise spin rank to exterior rigidity. At nonzero coupling the matched end contains an open Einstein region. Whether a smooth scalar can vary between this region and the horizon outside the rigidity hypotheses remains open.

Sections~\ref{sec:theory}--\ref{sec:slow} develop the curvature test, spherical reference and slow-rotation constraints. Section~\ref{sec:finite} constructs local vacua and tests extension to infinity. Section~\ref{sec:globalresults} treats horizon regularity, rigidity and charges. Section~\ref{sec:conclusions} discusses global existence.

\section{Theory, conventions and a test for Einstein metrics}\label{sec:theory}\label{s2:variation}\label{s2:theorem}\label{s2:spectrum}\label{s2:pert}

Let $e^a{}_\mu$ be a real, invertible $C^2$ coframe on a connected region, with inverse $E_a{}^\mu$, positive determinant $e=\sqrt{-g}$ and a flat, metric-compatible $C^1$ spin connection $\omega$. Greek indices refer to spacetime. The frame metric is $\eta_{ab}=\operatorname{diag}(-1,1,1,1)$. For the Levi-Civita connection the conventions are $[\nabla_\mu,\nabla_\nu]X^\rho=R^\rho{}_{\sigma\mu\nu}X^\sigma$ and $R_{\sigma\nu}=R^\rho{}_{\sigma\rho\nu}$. Using brackets of weight one half, define $T^\rho{}_{\mu\nu}=2E_a{}^\rho (\partial_{[\mu}e^a{}_{\nu]}+\omega^a{}_{b[\mu}e^b{}_{\nu]})$,
and let $V_\mu=T^\rho{}_{\rho\mu}$. The torsion scalar and boundary term satisfy~\cite{krssak,covariant}
\begin{align}
 \tau&=-\tfrac14 T_{\rho\mu\nu}T^{\rho\mu\nu}-\tfrac12 T_{\rho\mu\nu}T^{\nu\mu\rho}+V_\mu V^\mu,\label{s2:tau}\\
 R&=\tau+B,\qquad B=2e^{-1}\partial_\mu(eV^\mu).\label{s2:boundary}
\end{align}
Write $f=F_\tau=1+2\alpha\tau$ and $q(t)=t(4\Lambda-t)/2$. Variation of Eq.~(\ref{eq:action}) gives the vacuum equation~\cite{krssak,covariant,hohvar}
\[
 \mathcal E^\nu{}_\lambda=fG^\nu{}_\lambda
 -\tfrac12(F-\tau f)\delta^\nu{}_\lambda
 +\tfrac12 P_\lambda{}^{\mu\nu}\partial_\mu f=0 .
\]
In terms of $\mathcal K$ from Eq.~(\ref{eq:diagnostic}), this becomes
\begin{align}
f\mathcal K^\nu{}_\lambda&=\alpha\big[q(\tau)\delta^\nu{}_\lambda-P_\lambda{}^{\mu\nu}\partial_\mu\tau\big],\label{s2:mixed}\\
 P_\lambda{}^{\mu\nu}&=-T_\lambda{}^{\mu\nu}+T^{\mu\nu}{}_\lambda-T^{\nu\mu}{}_\lambda\nonumber\\
 &\quad+2\delta^\mu_\lambda V^\nu-2\delta^\nu_\lambda V^\mu.\label{s2:explicitP}
\end{align}
The contractions $P_\nu{}^{\mu\nu}=-4V^\mu$ and $G^\nu{}_\nu=-R$ give $fR=2(\tau f-F)-2V^\mu\partial_\mu f$. Lowering the first index of $\mathcal E^\nu{}_\lambda$ and taking the antisymmetric part gives $2\mathcal E_{[\lambda\kappa]}=\mathcal B_{\lambda\kappa}{}^\mu\partial_\mu f=0$. The equivalent frame and coordinate expressions for its coefficients are
\begin{align}
 \mathcal B_{ab}{}^\mu&=e^{-1}D_\nu[e(E_a{}^\mu E_b{}^\nu-E_b{}^\mu E_a{}^\nu)],\label{s2:spin}\\
 \mathcal B_{\lambda\kappa}{}^\mu&=T^\mu{}_{\lambda\kappa}-\delta^\mu_\lambda V_\kappa+\delta^\mu_\kappa V_\lambda.\label{s2:spincheck}
\end{align}
Here $D$ acts on Lorentz indices. For $\alpha\ne0$, the six spin equations are linear in the gradient of the computed $\tau$~\cite{golrank}. Stationarity and axial symmetry leave only the $r,\theta$ columns of $\mathcal B$. Rank two forces $\mathrm d\tau=0$, rank one restricts the gradient to a line, and rank zero leaves it unconstrained at that point. The ten symmetric equations must hold in each case.

A vacuum with constant scalar $t$ and $f(t)\ne0$ is Einstein, with $R_{\mu\nu}=\lambda g_{\mu\nu}$ and $\lambda=[tf(t)-F(t)]/[2f(t)]$~\cite{covariant,awaddiag}. Conversely, suppose the vacuum metric is Einstein and $\alpha\ne0$. Since $P_\lambda{}^{\mu\nu}$ is antisymmetric in $\mu,\nu$, contracting Eq.~(\ref{s2:mixed}) with $\partial_\nu\tau$ gives $p_\lambda(\tau)\,\mathrm d\tau=0$, where $p_\lambda(t)=\alpha t^2-4\alpha\lambda t+2(\Lambda-\lambda)$.
A primitive of $p_\lambda$ is constant along the solution. Its level sets are finite, so connectedness forces $\tau$ to be constant. Substitution then gives $p_\lambda(\tau)=0$. Any pair inducing this Einstein metric and realizing a constant root solves the equations. This includes the degenerate case $F=f=0$~\cite{calza}, which here requires $t=-1/(2\alpha)$ and $\Lambda=-1/(8\alpha)$. For $\lambda=\Lambda$ the roots are $0$ and $4\Lambda$. Decay selects zero.

The same contraction for a general vacuum shows that $f\mathcal K-\alpha q(\tau)I$ is singular. At a regular point of $\tau$ its left kernel contains $\mathrm d\tau$, and at a critical point the whole matrix vanishes. In the latter case, if $f\ne0$, Eq.~(\ref{eq:diagnostic}) gives $\mathcal D=16\sum_{j=1}^4(\ell^2\alpha q/f)^{2j}$.

When $\mathcal D=0$, Newton's identities imply that $\mathcal K$ is nilpotent, possibly nonzero. Thus $\det(f\mathcal K-\alpha q I)=(\alpha q)^4=0$, even at $f=0$. At nonzero coupling this proves $\mathcal D>0$ wherever $\tau\notin\{0,4\Lambda\}$. On a connected open set with $\mathcal D=0$ at $\alpha\ne0$, continuity fixes one root of $q$, whence $\mathcal K=0$ if $f\ne0$. In particular, if $\mathcal D$ is analytic on a connected exterior and vanishes near infinity, it vanishes throughout. Zero boundary data then force $\tau=0$ without any analyticity assumption on the connection.

At fixed $\Lambda$, let a family of vacua approach Kerr--AdS as $\alpha\to0$. Assume $g_\alpha$ is differentiable at zero in $C^2_{\rm loc}$ and $(e_\alpha,\omega_\alpha)\to(\bar e,\bar\omega)$ in $C^2_{\rm loc}\times C^1_{\rm loc}$ in common charts and gauges. Set $s=\tau[\bar e,\bar\omega]$ and $\mathcal K_{(1)}=\partial_\alpha\mathcal K|_0$. Dividing the spin equation by $2\alpha$ before taking the limit and using $\overline{\mathcal K}=0$ in Eq.~(\ref{s2:mixed}) gives
\begin{equation}
\begin{gathered}
\overline{\mathcal B}\,\mathrm ds=0,\\
 \mathcal K_{(1)}{}^\nu{}_\lambda=q(s)\delta^\nu{}_\lambda-\bar P_\lambda{}^{\mu\nu}\partial_\mu s.
\end{gathered}\label{s2:linear}
\end{equation}
Where $\mathrm ds\ne0$, it is a left eigencovector of $\mathcal K_{(1)}$ with eigenvalue $q(s)$. A varying $s$ therefore gives $\mathcal K_{(1)}\ne0$ on an open set. This response is invariant under infinitesimal coordinate transformations and variations of the Kerr parameters because $\overline{\mathcal K}=0$ for the entire family at fixed $\ell$. With its first index lowered, $\mathcal K_{(1)}$ is symmetric and conserved. The conservation law following Eq.~(\ref{s5:source}) holds in the distributional sense at the stated regularity.

All background traces in Eq.~(\ref{eq:diagnostic}) vanish. Hence, with $\delta R=\partial_\alpha R|_0$, $\mathcal D=\alpha^2\ell^4(\delta R)^2+o(\alpha^2)$.
At a point where $\delta R=0$, higher power traces can still detect a curvature change, as in Sec.~\ref{s5:unitseed}.

\section{A regular spherical reference and its spin constraint}\label{sec:spherical}

To isolate the effect of rotation, start with a regular Schwarzschild--AdS pair. In Cartesian coordinates let $r=|x|$, $n^i=x^i/r$ and $k=\mathrm dt+\mathrm dr=\mathrm dv$, so that $k^a=(-1,n^i)$ in the flat background frame. With $H=m/r+\Lambda r^2/6$, $h=1-2H$ and $m>0$, the Kerr--Schild construction~\cite{frob} gives
\begin{align}
e^a{}_\mu&=\delta^a{}_\mu+Hk^ak_\mu,\qquad\omega=0,\nonumber\\
 E_a{}^\mu&=\delta_a{}^\mu-Hk^\mu k_a,\label{s3:ks}\\
 V_\mu&=(H'+2H/r)k_\mu\nonumber\\
 &=(m/r^2+2\Lambda r/3)k_\mu.\label{s3:trace}
\end{align}
Since $\mathrm dk=0$, the torsion is $T^\rho{}_{\mu\nu}=2\partial_{[\mu}(Hk^\rho)k_{\nu]}$. Its trace gives $B=4\Lambda=R$, so $\tau=0$ and the pair solves the vacuum equations at every coupling. In ingoing coordinates,
\[
\begin{aligned}
 e^0&=(1-H)\mathrm dv-\mathrm dr,\\
 e^i&=n^i(\mathrm dr+H\,\mathrm dv)+r\,\mathrm dn^i .
\end{aligned}
\]
The radial block has unit determinant, and the $r\,\mathrm dn^i$ span the angular cotangent space even at the poles. The coframe is therefore regular across the future horizon at $2m=r_h(1+r_h^2/\ell^2)$.

Relative to $m=0$, the coframe and trace change by $(m/r)k^a\mathrm dv$ and $(m/r^2)\mathrm dv$. Put $z=\ell/r$ and $e^\pm=e^0\pm n_i e^i$. A common Lorentz boost of the two pairs sends $e^+$ to $\hat e^+=e^+/z$ and $e^-$ to $\hat e^-=ze^-$. Thus
\begin{equation}
\begin{aligned}
z\hat e^+&=\mathrm dv,\\
 z\hat e^-&=(1+z^2-2mz^3/\ell)\,\mathrm dv+2\ell\,\mathrm dz,
\end{aligned}\label{s3:conformal}
\end{equation}
showing uniform agreement of the leading conformal coframes over the sphere. In the original Cartesian coordinates let $Q_i{}^j=r\partial_i n^j=\delta_i{}^j-n_i n^j$, $w=2H/r$ and $u=H'+H/r=\Lambda r/2$. Eq.~(\ref{s2:spincheck}) gives
\begin{align}
\mathcal B_{0i}{}^0&=-wn_i,\qquad \mathcal B_{ij}{}^0=0,\nonumber\\
 \mathcal B_{0i}{}^j&=wn_i n^j+uQ_i{}^j,\nonumber\\
 \mathcal B_{ij}{}^k&=u(n_i\delta_j{}^k-n_j\delta_i{}^k),\label{s3:spinrows}\\
 \Delta_{\mathcal B}&=wu^2=\tfrac14\Lambda^2(2m+\Lambda r^3/3),\nonumber\\
 \Delta_{\mathcal B}'&=\Lambda^3r^2/4.\label{s3:minor}
\end{align}
The spatial block $\mathcal B_{0i}{}^j$ has a simple determinant zero at $r_{\rm b}^3=2m\ell^2=r_h^3+\ell^2r_h$, where the stationary kernel is radial. In a formal stationary spin expansion at fixed $\alpha\ne0$, differentiable termwise on compact exterior sets, the first potentially varying coefficient satisfies $\mathcal B^{(0)}\,\mathrm d\tau_n=0$. Eq.~(\ref{s3:minor}) forces its gradient to vanish off $r_{\rm b}$ and continuity extends this to the sphere itself. Induction and zero boundary data at each order give $\tau=0$ and hence $\mathcal K=0$ formally.

\section{What slow rotation can establish}\label{sec:slow}

The spin expansion is formal, with falloff imposed at each order. In the spherical ingoing coframe replace $\mathrm dn^i$ by $\mathrm dn^i-A(r)Y^i\mathrm dv$, keeping $\omega=0$. Here $Y^i=\partial_\phi n^i=(-n^2,n^1,0)$ vanishes at the poles. The resulting metric $g_A$ replaces $\mathrm d\phi$ by $\mathrm d\phi-A\,\mathrm dv$. In $(v,r,\theta,\phi)$ its density is $e=r^2\sin\theta$ and $V^\mu=(0,H'+2H/r,0,-A/r)$. Hence $B=4\Lambda$ and
\begin{equation}
 \tau=R[g_A]-4\Lambda=\tfrac12r^2\sin^2\theta\,(A')^2.\label{s4:shear}
\end{equation}
For $A=\varepsilon W$, the scalar starts at order $\varepsilon^2$, so the linearized metric equation is Einstein's. In the ingoing chart, $\mathcal K^v{}_\phi=R_{r\phi} =-\frac{\sin^2\theta}{2r^2}(r^4A')'$.
The dipole equation $(r^4W')'=0$ thus gives $W=C_0+C_1/r^3$~\cite{boehmerwright}. A nonrotating boundary fixes $C_0=0$. In the exterior use $\mathrm dv=\mathrm dt+\mathrm dr/h$ and $\mathrm d\phi=\mathrm d\Phi+A\,\mathrm dr/h$. Matching the Kerr--AdS shift $\Omega=2ma/r^3+O(a^3)$ in Eq.~(\ref{s5:adm}) at $a=\varepsilon a_1$ fixes $C_1=2ma_1\equiv2j$~\cite{gibbons}.

Varying $A$ after angular integration, as in Camci's radial reduction~\cite{camci}, gives
\[
 \partial_r\left\{r^4A'[1+4\alpha r^2(A')^2/5]\right\}=0 ,
\]
where $4/5=\langle\sin^4\theta\rangle/\langle\sin^2\theta\rangle$ for the spherical average. This projection misses an angular constraint. For the coefficient $\sigma_2=18j^2\sin^2\theta/r^6$ of $\varepsilon^2$ in $\tau$, $(\mathcal B^{(0)}\mathrm d\sigma_2)_{v\theta} =18\Lambda j^2\sin\theta\cos\theta/r^5$.
More generally, $(\mathcal B\,\mathrm ds)_{i\phi}=rA\sin^2\theta\,\partial_i s$ for $i=r,\theta$ and any stationary axisymmetric scalar $s$. At $\alpha\ne0$ the choice $s=\tau$ gives $A(A')^2=0$. Thus $A^2$ is constant, and the boundary condition $A\to0$ excludes every nonzero shear in this fixed pair.

A radial boost of the spherical coframe, $\lambda^{0i}=\chi(r,\theta)n^i$ at fixed $\omega=0$, changes the scalar without changing the metric. It gives $\delta V^r=2H\chi/r$ and $\delta V^\theta=\delta V^\phi=0$, so Eq.~(\ref{s2:boundary}) yields $\delta\tau=-4r^{-2}\partial_r(rH\chi)$. Suppose all lower scalar coefficients vanish. To cancel a smooth order-$n$ coefficient $\sigma_n$, regularity at the simple zero $r_{\rm b}$ of $rH$ fixes the integration constant at each latitude. For $\sigma_n=O(r^{-3-\eta})$ uniformly in angle, $\eta>0$, the resulting boost and its uniform limit are
\begin{equation}
\begin{aligned}
\chi_n&=\frac{1}{4rH}\int_{r_{\rm b}}^r t^2\sigma_n(t,\theta)\,\mathrm dt,\\
 \lim_{r\to\infty}r^3\chi_n&=-\frac{\ell^2}{2}\int_{r_{\rm b}}^\infty t^2\sigma_n(t,\theta)\,\mathrm dt.
\end{aligned}\label{s4:inverse}
\end{equation}
Since $(rH)'(r_{\rm b})=-3r_{\rm b}^2/(2\ell^2)$, the quotient extends with $\chi_n(r_{\rm b},\theta)=-\ell^2\sigma_n(r_{\rm b},\theta)/6$. It is regular at the horizon, where $H=1/2$. The stronger decay $\chi_n=o(r^{-3})$ holds precisely when the moment in Eq.~(\ref{s4:inverse}) vanishes at every angle.

For the dipole, $\chi_2=-3j^2\sin^2\theta/(2mr^3)$ cancels the shear contribution to the scalar. The metric must still solve the second-order equations. For $g=g_A+\varepsilon^2 q+O(\varepsilon^3)$ in the same first-order gauge, zero scalar boundary data and the induction in Sec.~\ref{sec:spherical} give $R=4\Lambda$ order by order. Eq.~(\ref{s4:shear}) then requires $(DR)_{g_{A=0}}[q]=-12j^2[1-P_2(\cos\theta)]/r^6$,
where $P_2(x)=(3x^2-1)/2$.

For a real static Schwarzschild--AdS seed of constant scalar in the spherical class of Coley \textit{et al.}~\cite{coleyclass}, isotropy makes two stationary spin rows purely radial. Their Eq.~(48) gives coefficients proportional to $\cos\gamma\sinh\psi$ and $\sin\gamma\cosh\psi$, with rapidity $\psi$ and rotation $\gamma$. Simultaneous vanishing on an interval requires $\psi=0$ and $\cos\gamma=\delta=\pm1$. With $b=\sqrt h$ and $\tau=-T$, their Eq.~(50) then gives $\tau_\delta=2(b+\delta)[(b+\delta)/r+2b']/r$. This expression is analytic for $r>r_h$ and diverges as $2\delta\sqrt{h'(r_h)}/[r_h\sqrt{r-r_h}]$ at the horizon. It cannot be constant on any interval. Consequently $\partial_r\tau_n=0$ on a dense set and hence everywhere. An angle-independent boundary value fixes each coefficient, and zero boundary coefficients give a formal Einstein metric.

The first unmatched metric coefficient relative to Kerr--AdS solves the homogeneous linearized Einstein equations on Schwarzschild--AdS. Suppose each successive difference satisfies Kodama's horizon regularity, orthonormal-frame falloff and exceptional-mode gauge conditions~\cite{kodama}. His Theorem~1 leaves only mass and spin shifts modulo gauge. Matching them recursively at fixed $\Lambda$ and axis gives formal agreement with Kerr--AdS. Convergence does not follow from this order-by-order argument.

\begin{figure*}[t]
\centering
\includegraphics[width=\textwidth]{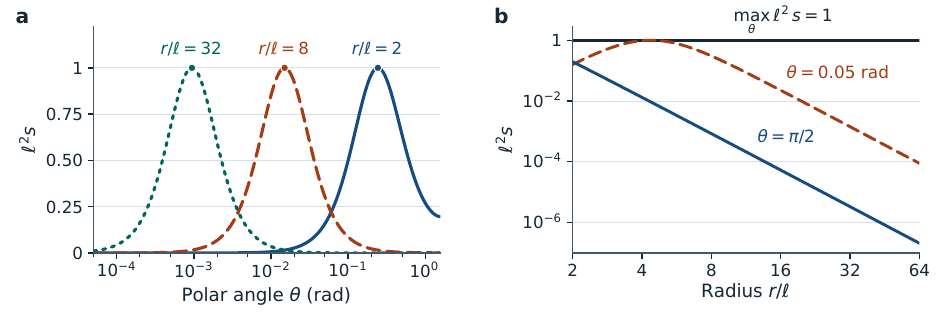}
\caption{Nonuniform decay of $\ell^2s=4w/(1+w)^2$, $w=(\varrho/\ell)^2$, in the rotated ZAMO family at $r_+=\ell$, $a=\ell/4$. \textbf{a} The northern peak at $w=1$ (dots) approaches the pole as $r/\ell$ increases from 2 to 8 and 32. The southern peak follows by reflection. \textbf{b} At both fixed angles the scalar decays as $r^{-4}$ at large radius, while the angular maximum stays at one}\label{fig:polar}
\end{figure*}

\section{Local solutions and obstructions at finite spin}\label{sec:finite}

\subsection{Kerr--AdS data and the connection equations}\label{s5:system}

Consider Kerr--AdS with $0<|a|<\ell$ and a simple outer horizon at $r_+$, so that $\Delta(r_+)=0$ and $\Delta'(r_+)>0$. In Boyer--Lindquist coordinates the metric functions are~\cite{gibbons}
\begin{equation}
\begin{aligned}
\Delta&=(r^2+a^2)(1+r^2/\ell^2)-2mr,\\
 \Sigma&=r^2+a^2\cos^2\theta,\qquad \Xi=1-a^2/\ell^2,\\
 \delta&=1-(a^2/\ell^2)\cos^2\theta.
\end{aligned}\label{s5:kerr}
\end{equation}
The $2\pi$-periodic azimuth $\Phi=\varphi+at/\ell^2$ is nonrotating at infinity. In this frame the metric is
\begin{equation}
\begin{aligned}
\bar g&=-N^2\mathrm dt^2+b^2\mathrm dr^2+c^2\mathrm d\theta^2\\
 &\quad+\rho^2(\mathrm d\Phi-\Omega\,\mathrm dt)^2,\\
 \mathcal A&=(r^2+a^2)^2\delta-a^2\Delta\sin^2\theta,\\
 b^2&=\Sigma/\Delta,\qquad c^2=\Sigma/\delta,\\
 \rho^2&=\frac{\mathcal A\sin^2\theta}{\Xi^2\Sigma},\qquad
 N^2=\frac{\Sigma\Delta\delta}{\mathcal A},\\
 \Omega&=\frac{2amr\delta}{\mathcal A}.
\end{aligned}\label{s5:adm}
\end{equation}
The area density of the Killing orbits is $\varrho=N\rho=\sqrt{\Delta\delta}\sin\theta/\Xi$. Write $e=\varrho bc$, $u=\log(\varrho/\ell)$ and $\Omega_H=\Omega(r_+,\theta)$. Since \(\mathcal A=(r^2+a^2)\Xi\Sigma+2ma^2r\sin^2\theta>0\), \(\Omega\ne0\) throughout the exterior. The coupling expansion assumes $\max(|\alpha|/\ell^2,|\alpha|/r_+^2)\ll1$ at fixed $a$, with $f>0$. The benchmark \(r_+=\ell,\ a=\ell/4\) gives \(m=17\ell/16\).

On a free-orbit patch ($r>r_+$, $0<\theta<\pi$), choose a coframe invariant under both Killing fields. Symmetry and flatness determine the local form of the connection~\cite{jarv,axial,symmetry}. In this gauge the limiting spin problem is
\begin{align}
\bar\omega&=L^{-1}(U\,\mathrm dt+V\,\mathrm d\phi)L+L^{-1}\mathrm dL,\nonumber\\
 L&=L(r,\theta)\in SO^+(1,3),\quad [U,V]=0,\label{s5:flat}\\
 s&=\tau[\bar e,\bar\omega(L)],\qquad
 \overline{\mathcal B}_{ab}{}^i\partial_i s=0.\label{s5:selection}
\end{align}
Here $i\in\{r,\theta\}$, and $U,V$ are the constant time and axial lifts for the chosen azimuth $\phi$. The axial generator $V$ is distinct from the torsion trace $V_\mu$. At a smooth pole $V$ is conjugate to a unit rotation. Its centralizer in the Lorentz algebra is spanned by $V$ and the boost along the axis.

Write $K=\partial_t|_\varphi$, $M=\partial_\varphi$ and $k=K_\infty=\partial_t|_\Phi=K-(a/\ell^2)M$. For a symmetry $X$ in a parallel coframe, its lift $\mathcal J_X$ is defined by $\mathcal L_X e=\mathcal J_X e$. If $K$ has lift $U$, then $k$ has lift $U-aV/\ell^2$. The stationary limit of $K$ is given by $f_K=-\bar g(K,K)=0$.

Table~\ref{s5:families} uses $J_{ij}$ for rotation from leg $i$ toward $j$. Joint Lorentz transformations mix the spin rows invertibly and preserve $s$.

\begin{table*}[t]
\caption{Spin constraints and exterior tests. The first column gives the time generator and the time and axial lifts. The first four rows keep the Kerr--AdS metric fixed. The last two distinguish the local coupled solution from the global reference.}\label{s5:families}
\centering
\begingroup\small
\setlength{\tabcolsep}{0pt}
\renewcommand{\arraystretch}{1.07}
\begin{tabular}{@{}>{\raggedright\arraybackslash}p{.17\linewidth}@{\hspace{.02\linewidth}}>{\raggedright\arraybackslash}p{.22\linewidth}@{\hspace{.02\linewidth}}>{\raggedright\arraybackslash}p{.255\linewidth}@{\hspace{.02\linewidth}}>{\raggedright\arraybackslash}p{.295\linewidth}@{}}
\toprule
Time and lifts & Prescribed data & Equations and outcome & Horizon, axis and infinity\\
\midrule
$k$, $(0,0)$ & ZAMO, zero connection & Rank one. Computed $s_Z$ fails spin transport on every open patch. & Trace norm diverges at horizon and poles. Excluded for $\alpha\ne0$.\\[3pt]
$k$, $(0,0)$ & Meridional rotation, Eq.~(\ref{s5:quad}) & Limiting spin equation admits local variation. & Axial lift excludes a regular pole. Nonzero profiles fail uniform decay.\\[3pt]
$K$, $(0,J_{23})$ & Carter, leg 3 fixed & Both sheets obey $C\cdot v=z_C$. Neither satisfies $X_vs[v]=0$ on an open set. & Local exclusion suffices. No extension of a varying solution in this family.\\[3pt]
$k$, $(0,J_{12})$ & Radial boost and tangent rotation, Eq.~(\ref{s5:twocoframe}) & Spin equation forces constant $s$. Eq.~(\ref{s5:constcontrol}) gives local $s=0$. & Local example only. Horizon and boundary matching require further conditions.\\[3pt]
$K$ or $k$, $(0,J_{23})$ & Equatorial $s_0$ and angle, metric to be solved for & Exact coupled vacua, $\mathrm d\tau\ne0$ locally (Theorem~\ref{s5:varyingseedtheorem}). & Limiting pairs are singular at a stationary limit and fail the trace test in Eq.~(\ref{s5:globalboundary}).\\[3pt]
$k$, $(0,J_{12})$ & Kerr--AdS, boost and angular phase of Theorem~\ref{s5:globalKerrcontrol} & Exact vacuum, $\tau=0$. Full off-axis rank for the spins of Theorem~\ref{s6:rankthm}. & Smooth across future horizon and both poles. Uniform AdS matching.\\
\bottomrule
\end{tabular}
\endgroup
\end{table*}

\subsection{The ZAMO coframe and its meridional rotations}\label{s5:local}

Consider the zero-angular-momentum observer (ZAMO) coframe $(N\,\mathrm dt,b\,\mathrm dr,c\,\mathrm d\theta, \rho(\mathrm d\Phi-\Omega\,\mathrm dt))$
with only $\bar\omega^1{}_2=-\bar\omega^2{}_1=\mathrm d\beta(r,\theta)$ allowed to be nonzero. For all $\beta$ the only nonzero meridional row is $\overline{\mathcal B}_{r\theta}{}^i=(u_\theta,-u_r)$. Since $\Delta''>0$ and $\Delta'(r_+)>0$, $u_r=\Delta'/(2\Delta)>0$. The matrix has rank one and kernel spanned by $\mathrm du$. The spin equation thus requires the computed scalar to be constant on each connected level of $u$.

Let $s_Z$ denote the scalar at $\mathrm d\beta=0$. Set $y=\cos\theta$, $\kappa=a^2/\ell^2$ and $Y=(1-y^2)(1-\kappa y^2)$. In $(t,r,y,\Phi)$ the volume density is $\Sigma/\Xi$. The only nonzero components of the torsion trace are
\[
 V_r=-\frac{\Delta'}{2\Delta}-\frac r\Sigma,\qquad
 V_y=-\frac{Y'}{2Y}-\frac{a^2y}{\Sigma}.
\]
Since $\Delta''(r)+Y''(y)=12\Sigma/\ell^2$, Eq.~(\ref{s2:boundary}) gives
\begin{equation}
 s_Z=\frac2\Sigma\left[
 \partial_r\left(\frac{r\Delta}{\Sigma}\right)
 +\partial_y\left(\frac{a^2yY}{\Sigma}\right)\right].
 \label{s5:zamoscalar}
\end{equation}
In particular $s_Z=6/\ell^2+O(r^{-2})$ uniformly for $|y|\le1$, while on the equator $s_Z(r,0)=6/\ell^2+2(1+\kappa)/r^2$.
The residual vanishes there by symmetry, since $u_\theta=\partial_\theta s_Z=0$. If $\mathrm du\wedge\mathrm ds_Z$ vanished on an open patch, analyticity would extend the identity to all free orbits. Each level of $u$ is a connected graph $r(\theta)$ tending to infinity at both poles since $\Delta$ increases from zero to infinity. Constancy on this graph would give $s_Z=6/\ell^2$ at the equator, a contradiction.

The same pair is singular at the horizon and both poles. Set $x=r-r_+$, $\Sigma_+=\Sigma(r_+,\theta)$ and $\vartheta=\min(\theta,\pi-\theta)$. The invariant $V_\mu V^\mu=(\Delta V_r^2+Y V_y^2)/\Sigma$ satisfies
\[
\begin{aligned}
 V_\mu V^\mu&=\frac{\Delta'(r_+)}{4\Sigma_+x}+O(1)
     &&(x\downarrow0),\\
 V_\mu V^\mu&=\frac{\Xi}{(r^2+a^2)\vartheta^2}+O(1)
     &&(\vartheta\downarrow0).
\end{aligned}
\]
The first limit holds at fixed nonpolar latitude and the second at fixed exterior radius. Both divergences persist in every Lorentz gauge.

The rotation changes $(V^r,V^\theta)$ by $(-\beta_\theta,\beta_r)/(bc)$. The scalar identity and the spin equation then give
\begin{gather}
s=s_Z+2(u_r\beta_\theta-u_\theta\beta_r)/(bc),\nonumber\\
 \mathrm du\wedge\mathrm ds=0,\qquad s=\sigma(u),\label{s5:localscalar}\\
 \begin{aligned}
 \beta(u,\theta)&=C(u)\\
 &\quad+\int_{\theta_*}^{\theta}
 \left.\frac{bc[\sigma(u)-s_Z]}{2u_r}\right|_{(r(u,\vartheta),\vartheta)}
 \,\mathrm d\vartheta .
 \end{aligned}\label{s5:quad}
\end{gather}
Integrating at fixed $u$ thus realizes any smooth profile $\sigma(u)$ locally.

Uniform decay forces $\sigma=0$ on the full exterior. Put $w=(\varrho/\ell)^2$ and write $s=G(w)$. At fixed $r$ the range of $w$ on the sphere is $[0,\Delta/(\ell^2\Xi^2)]$. For every continuous compactly supported $G$ on $[0,\infty)$ and all sufficiently large $r$, $\sup_\theta |G(w)|=\|G\|_\infty$.
Each level $w=w_0>0$ reaches infinity along $\sin\theta\sim\sqrt{\Xi w_0}(\ell/r)^2$. For $\ell^2s=\operatorname{sech}^2u=4w/(1+w)^2$ the peaks at $w=1$ approach the poles (\panelref{polar}{a}). At fixed nonpolar angles $w$ grows as $r^4$. The two rays in \panelref{polar}{b} thus exhibit $r^{-4}$ decay even as the angular maximum remains one. The trivial axial lift independently precludes the rotation required at a regular pole.

\subsection{Selecting the connection in a Carter coframe}\label{s5:carter}

In the Boyer--Lindquist azimuth $\varphi$, the Carter coframe for the metric in Eq.~(\ref{s5:adm}) is
\begin{equation}
\begin{aligned}
e^0&=\frac1b\left(\mathrm dt-\frac{a\sin^2\theta}{\Xi}\mathrm d\varphi\right),\\
 e^1&=b\,\mathrm dr,\qquad e^2=c\,\mathrm d\theta,\\
 e^3&=d\left(\frac{r^2+a^2}{\Xi}\mathrm d\varphi-a\,\mathrm dt\right),\\
 d&=\sin\theta/c.
\end{aligned}\label{s5:carterframe}
\end{equation}
\begin{theorem}[Carter connections fixing the third spatial leg]\label{s5:meridionalexclusion}
On the free-orbit exterior take $U=0$, $V=J_{23}$ relative to $K,M$. Hold $\bar\omega=J_{23}\,\mathrm d\varphi$ fixed and transform the coframe in Eq.~(\ref{s5:carterframe}) by any smooth $L(r,\theta)\in SO^+(1,2)$ fixing leg 3. If the pair satisfies Eq.~(\ref{s5:selection}), its scalar is constant.
\end{theorem}
\begin{proof}
First consider a rotation $L=R_{12}(\beta)$. In the original Carter coframe the independent connection components are
\[
 \bar\omega^2{}_1=\mathrm d\beta,\quad
 \bar\omega^3{}_1=\sin\beta\,\mathrm d\varphi,\quad
 \bar\omega^3{}_2=\cos\beta\,\mathrm d\varphi .
\]
Introduce the unit vector $v=(\sin\beta,\cos\beta)$ and set
\[
\begin{aligned}
 C&=(u_r/b,u_\theta/c),\qquad C^\perp=(-C_2,C_1),\\
 z_C&=\Xi/(\Sigma d),\qquad
 X_v=(v_1/b)\partial_r+(v_2/c)\partial_\theta .
\end{aligned}
\]
The $t\varphi$ and $r\theta$ spin rows are
\[
 -ad(v_1/b,v_2/c),\qquad
 (u_\theta-cz_Cv_2,-u_r+bz_Cv_1).
\]
Where $\mathrm ds\ne0$, their determinant must vanish and the first row must annihilate $\mathrm ds$. Thus $C\cdot v=z_C$ and $X_vs=0$. With $k_a=a^2/\ell^2$ and $x=\cos^2\theta$,
\begin{equation}
 \Sigma(|C|^2-z_C^2)=\frac{(\Delta')^2}{4\Delta}+4k_ax-\frac{\Xi^2}{1-k_ax}>0 .
 \label{s5:gap}
\end{equation}
The angular terms sum to at least $-\Xi$. The radial numerator $(\Delta')^2-4\Xi\Delta$ is positive at the horizon and has positive derivative $2\Delta'(\Delta''-2\Xi)$ outside. Thus the two possible orientations form distinct analytic sheets,
\[
 v_\pm=\frac{z_CC\pm\sqrt{|C|^2-z_C^2}\,C^\perp}{|C|^2}.
\]
On each sheet $\beta_i=v_2\partial_i v_1-v_1\partial_i v_2$. The trace and the scalar follow from
\[
\begin{aligned}
 V_r&=-\partial_r\log(\varrho c)+bz_Cv_1+(b/c)\beta_\theta,\\
 V_\theta&=-\partial_\theta\log(\varrho b)+cz_Cv_2-(c/b)\beta_r,\\
 s[v]&=4\Lambda-\frac2e\left[\partial_r\frac{eV_r}{b^2}
                  +\partial_\theta\frac{eV_\theta}{c^2}\right].
\end{aligned}
\]

To test both sheets at large $r$, in units $\ell=1$, put $S=\sin\theta\sqrt\delta$, $\epsilon=\lim_{r\to\infty}v_2=\pm1$ and $U_1=\tfrac12(\Xi/S-\epsilon\sqrt\delta\,\partial_\theta\log S)$.
Near the equator $v_1=U_1/r+O(r^{-3})$ and $v_2=\epsilon+O(r^{-2})$. Substitution gives $s=6+t_2(\theta)/r^2+O(r^{-3})$, with
\[
\begin{aligned}
 -\tfrac12 t_2={}&10k_ax-2(1+k_a)+\Xi U_1/S\\
 &+\epsilon\sqrt\delta\, U_1'
       +3\epsilon(SU_1)'/\sin\theta ,
\end{aligned}
\]
where primes denote $\theta$ derivatives. At the equator $t_2=-\Xi^2$ and $t_2'=-2\epsilon\Xi(1+k_a)$. Restoring $\ell$ gives
\begin{equation}
\begin{aligned}
&\lim_{r\to\infty} r^3 X_{v_\pm}s[v_\pm](r,\pi/2)\\
 &\quad=\Xi^3-2\Xi(1+k_a)\\
 &\quad=\Xi(k_a^2-4k_a-1)<0 .
\end{aligned}\label{s5:tiltlimit}
\end{equation}
A smooth candidate must follow one sheet locally by Eq.~(\ref{s5:gap}). Its residual $X_vs[v]$ cannot vanish on any open set, since it is analytic and has the nonzero asymptotic coefficient in Eq.~(\ref{s5:tiltlimit}).

For general $L$, let $(m_0,x_1,x_2)=(L\hat e_0,L\hat e_1,L\hat e_2)$ in the fixed internal basis, and put $n=\hat e_3$, $k_2=\hat e_2$. For a nonzero meridional kernel covector $q$ set $p=x_1 q_r/b+x_2 q_\theta/c,\qquad D_q=q_r\partial_\theta-q_\theta\partial_r$.
The inverse azimuthal leg with raised internal index is $-f_Cm_0+z_Cn$, with $f_C=ab\Xi/\Sigma\ne0$. Since $Vw=n(k_2\cdot w)-k_2(n\cdot w)$ for any internal vector $w$, Eq.~(\ref{s2:spin}) gives
\begin{equation}
\begin{aligned}
&D_q(\varrho x_1\wedge x_2)=e z_Cp\wedge k_2\\
 &\quad+e f_C n\wedge[(k_2\cdot p)m_0-(k_2\cdot m_0)p].
\end{aligned}\label{s5:subgroup}
\end{equation}
Projection onto $n\wedge n^\perp$ forces $k_2\cdot p=k_2\cdot m_0=0$, since $p$ and $m_0$ are orthogonal and non-null. Hence $m_0$ lies in the $01$ plane, and $L=B_{01}(h)R_{12}(\beta)$ locally. Rescale $q$ to $(b\cos\beta,-c\sin\beta)$. Then $p=B_{01}(h)\hat e_1$, $x_1\wedge x_2=p\wedge k_2$ and $D_q=bcX_v$. Comparing the $p\wedge k_2$ and $m_0\wedge k_2$ components of Eq.~(\ref{s5:subgroup}) yields $C\cdot v=z_C$ and $X_vh=0$.

Moving the boost into the connection adds $K_{01}\,\mathrm dh$ because $K_{01}$ commutes with $J_{23}$. The rotated coframe has $E_{[0}^rE_{1]}^\theta=0$, so this term leaves the meridional trace unchanged. The Killing components do not contribute to the divergence by symmetry. Hence $s=s[v]$. Wherever $\mathrm ds\ne0$, taking $q$ proportional to $\mathrm ds$ again requires $X_vs[v]=0$ on a patch, contrary to Eq.~(\ref{s5:tiltlimit}).
\end{proof}

\subsection{Radial boosts and angular rotations in a nonrotating frame}\label{s5:boost}

In a fixed Cartesian internal frame let \((\mathbf n,\mathbf e_\theta,\mathbf e_\Phi)\) be the orthonormal spherical triad at \((\theta,\Phi)\). Rotate its tangent basis to \(\mathbf u=\cos\gamma\,\mathbf e_\theta+\sin\gamma\,\mathbf e_\Phi\), \(\mathbf w=-\sin\gamma\,\mathbf e_\theta+\cos\gamma\,\mathbf e_\Phi\). A radial boost gives
\begin{equation}
\begin{aligned}
e^0&=N\cosh\eta\,\mathrm dt+b\sinh\eta\,\mathrm dr,\\
 \mathbf e&=\mathbf n(N\sinh\eta\,\mathrm dt+b\cosh\eta\,\mathrm dr)\\
 &\quad+\mathbf u\,c\,\mathrm d\theta+\mathbf w\,\rho(\mathrm d\Phi-\Omega\,\mathrm dt).
\end{aligned}\label{s5:twocoframe}
\end{equation}
\begin{theorem}[radial boosts and tangent-plane rotations]\label{s5:boostexclusion}
For the coframe in Eq.~(\ref{s5:twocoframe}) take the Cartesian spin connection to vanish, with zero $k$ lift and unit axial lift. For all smooth real $\eta(r,\theta)$ and $\gamma(r,\theta)$, Eq.~(\ref{s5:selection}) forces $s$ to be constant on the free-orbit exterior.
\end{theorem}
\begin{proof}
Write $F_r=N(\rho+c\sin\theta)$, $F_\theta=b\rho\Omega\sin\theta$, $X=\cosh\eta\cos\gamma$ and $Y=\sinh\eta\sin\gamma$. Relative to $\eta=\gamma=0$, the trace densities $eV^r,eV^\theta$ change by $F_r(X-1),F_\theta Y$, respectively. With $s_{00}$ the scalar at $\eta=\gamma=0$,
\[
 s=s_{00}-\frac2e
 \left[\partial_r\{F_r(X-1)\}+\partial_\theta(F_\theta Y)\right].
\]

Consider compactly supported variations of $\eta,\gamma$ in $J_w=\int ew\tau\,\mathrm dr\,\mathrm d\theta$ at fixed weight $w$. Flatness and antisymmetry imply $D_\mu(e\mathcal B_{ab}{}^\mu)=0$. By Eq.~(\ref{s5:variation}) and integration by parts, the two variation coefficients are projections of $\mathcal B\,\mathrm dw$. Thus they vanish when $w$ is set to $s$ after variation. Differentiating $X,Y$ then yields
\begin{equation}
\begin{gathered}
\begin{pmatrix}F_rA&F_\theta B_0\\-F_rB_0&F_\theta A\end{pmatrix}
 \binom{s_r}{s_\theta}=0,\\
 A=\sinh\eta\cos\gamma,\qquad B_0=\cosh\eta\sin\gamma.
\end{gathered}\label{s5:boostdet}
\end{equation}
The determinant is $F_rF_\theta(\sinh^2\eta+\sin^2\gamma)$. Since $F_rF_\theta\ne0$, any patch with $\mathrm ds\ne0$ must have $\eta=0$ and $\cos\gamma=\sigma_0=\pm1$.

At either exceptional orientation, the independent $t\Phi$ spin row is $T^i{}_{t\Phi}=-E_a{}^i\partial_\Phi e^a{}_t$. It requires $Y_{\sigma_0}s_{\sigma_0}=0$, where
\[
 Y_{\sigma_0}=\Omega\rho\left(
 \frac{\sigma_0\sin\theta}{b}\partial_r+
 \frac{\cos\theta}{c}\partial_\theta\right).
\]
The corresponding scalar $s_{\sigma_0}$ is analytic on the free orbits, with trace densities
\begin{align}
 eV^r&=\sigma_0 F_r-\frac{\sin\theta}{2\Xi}(\Delta'+\Delta\,\partial_r\log\Sigma),\nonumber\\
 eV^\theta&=Nb\cos\theta-\frac{\delta\sin\theta}{\Xi}\partial_\theta\log(\sqrt{\Sigma\delta}\,\sin\theta).
 \label{s5:boosttrace}
\end{align}
At the equator put \(x=r-r_+\), \(d_+=\Delta'(r_+)\), \(e_+=r_+^2/\Xi\) and \(f_+=\sqrt{d_+}[\Xi^{-1}+r_+^2/(r_+^2+a^2)]\). Then \(b^{-1}\sim\sqrt{d_+x}/r_+\), \(e\to e_+\), \(F_r\sim f_+\sqrt x\), and \(s_{\sigma_0}=-\sigma_0 f_+/(e_+\sqrt x)+O(1)\). The convergent Laurent expansions in $\sqrt x$ allow termwise differentiation, giving
\begin{equation}
\begin{aligned}
&\lim_{x\downarrow0}xY_{\sigma_0}s_{\sigma_0}(r_++x,\pi/2)\\
 &\quad=\frac{\Omega_H d_+}{2r_+^4}\left(\frac{r_+^2+a^2}{\Xi}+r_+^2\right)\ne0.
\end{aligned}\label{s5:horizonresidue}
\end{equation}
Analyticity therefore rules out an open patch on which either residual vanishes.
\end{proof}

For $\gamma=0$ the scalar equation admits an explicit local solution,
\begin{equation}
\begin{gathered}
s=0,\qquad \cosh\eta=1+\frac{C(\theta)+I(r,\theta)}{F_r},\\
 I(r,\theta)=\tfrac12\int_{r_0}^{r}e(r',\theta)s_{00}(r',\theta)\,\mathrm dr'.
\end{gathered}\label{s5:constcontrol}
\end{equation}
On a compact interior patch choose $C(\theta)$ to make the right side greater than one. Both signs of $\eta$ give exact vacua for every coupling. The global construction in Sec.~\ref{s5:globalcontrol} also varies the angular basis.

For a constant-scalar seed the exceptional orientations have empty interior, since neither analytic $s_{\sigma_0}$ can be constant in view of its horizon divergence. The projected rows are thus independent on a dense set. In a formal stationary axisymmetric coupling expansion, divide the spin equation by $2\alpha$ before taking coefficients. If all lower coefficients are constant, $\overline{\mathcal B}\,\mathrm d\tau_n=0$ gives $\mathrm d\tau_n=0$ by continuity. Higher orders may leave the coframe family. Coefficientwise decay fixes every constant to zero.

\subsection{Connection constraints and the metric response}\label{s5:response}

At fixed coframe, vary the connection within the flat sector. In Eq.~(\ref{s2:boundary}) antisymmetry reduces second derivatives of the Lorentz generator $\lambda^{ab}$ to a vanishing curvature term. Thus
\begin{equation}
 \delta\omega^{ab}{}_{\mu}=D_\mu\lambda^{ab},\qquad
 \delta\tau=-\mathcal B_{ab}{}^\mu D_\mu\lambda^{ab}.\label{s5:variation}
\end{equation}

For $g_\alpha=\bar g+\alpha h_1+o(\alpha)$, lowering the first index in Eq.~(\ref{s2:linear}) with $\bar g$ gives
\begin{equation}
\begin{gathered}
\delta(G_{\mu\nu}+\Lambda g_{\mu\nu})[h_1]=\mathcal S_{\mu\nu},\\
 \mathcal S^\nu{}_\lambda=q(s)\delta^\nu{}_\lambda-
              \bar P_\lambda{}^{i\nu}\partial_i s,\\
 q(s)=\tfrac12 s(4\Lambda-s).
\end{gathered}\label{s5:source}
\end{equation}
The spin equation makes $\mathcal S_{\mu\nu}$ symmetric. To see why it is conserved, write $\bar\Gamma^\rho{}_{\lambda\nu}=\bar E_a{}^\rho\bar D_\lambda\bar e^a{}_\nu$. In a parallel gauge the diffeomorphism identity~\cite{hohvar} for the term linear in $\alpha$ in the coframe equation gives $\partial_\nu(\bar e\,\mathcal S^\nu{}_\lambda) =\bar e\,\mathcal S^\nu{}_\rho\bar\Gamma^\rho{}_{\lambda\nu}$.
The contorsion $\bar C=\bar\Gamma-\{\,\}_{\bar g}$ is antisymmetric in its outer indices after lowering the first. Thus $\bar\nabla_\nu\mathcal S^\nu{}_\lambda=\bar C_{\rho\lambda\nu}\mathcal S^{[\nu\rho]}=0$.

The trace of Eq.~(\ref{s2:mixed}) and the divergence identity in Eq.~(\ref{s2:boundary}) give the exact and linearized relations
\begin{equation}
\begin{aligned}
R-4\Lambda&=-4\alpha\nabla_\mu(\tau V^\mu),\\
 (DR)_{\bar g}[h_1]&=-4\bar\nabla_\mu(s\bar V^\mu).
\end{aligned}\label{s5:trace}
\end{equation}

Where $\mathrm ds\ne0$ and $q(s)\ne0$, a higher power trace detects the response even if $\delta R=0$ (Sec.~\ref{s2:spectrum}).

\subsection{Exact local vacua at finite spin}\label{s5:unitseed}

Choose the time leg along a timelike Killing field. For Boyer--Lindquist time $K$ the symmetry lifts are $U=0$, $V=J_{23}$, where $J_{23}$ rotates leg 2 toward leg 3. Set $A=\sqrt{-\bar g_{tt}}$, $W=\bar g_{t\varphi}/A^2$, $D=\varrho/A$ and $z=1/D$. The resulting threading coframe and connection are
\begin{equation}
\begin{aligned}
\bar e^0&=A(\mathrm dt-W\,\mathrm d\varphi),\qquad
 \bar e^3=D\,\mathrm d\varphi,\\
 \bar e^1&=b\,\mathrm dr,\qquad \bar e^2=c\,\mathrm d\theta,\\
 \bar\omega^2{}_1&=\mathrm d\beta,\qquad
 \bar\omega^3{}_1=\sin\beta\,\mathrm d\varphi,\\
 \bar\omega^3{}_2&=\cos\beta\,\mathrm d\varphi.
\end{aligned}\label{s5:thread}
\end{equation}

The remaining independent connection entries vanish. A boost with $\tanh\chi=abd$ aligns the Carter time leg with $K$. Writing $L=R_{12}(\beta)$, the flat connection is $L^{-1}VL\,\mathrm d\varphi+L^{-1}\mathrm dL$. Its single meridional spin equation is the quadratic specialization of the axial equation of Bahamonde \textit{et al.}~\cite{axial},
\begin{equation}
\begin{aligned}
X&=(u_\theta-cz\cos\beta)\partial_r\\
 &\quad+(-u_r+bz\sin\beta)\partial_\theta,\qquad Xs=0.
\end{aligned}\label{s5:threadrow}
\end{equation}
In the notation of their Eq.~(67), $(H_{00},H_{23},H_{11},H_{12})=(A,D,b\sin\beta,c\cos\beta)$ and $(Q_r,Q_\theta)=-(X^r,X^\theta)$. For the choice $K$, Eq.~(\ref{s5:gap}) gives $(u_r/b)^2+(u_\theta/c)^2>z_C^2 \ge z^2=\bar g^{\varphi\varphi}=z_C^2-f_C^2$.
Thus $X$ never vanishes in this region and $\mathrm ds$ is proportional to $-X^\theta\,\mathrm dr+X^r\,\mathrm d\theta$. The scalar identity supplies a second equation along the same field. Indeed, with $P=\varrho c/b$ and $Q=\varrho b/c$, the trace densities are
\begin{align}
 e V^r&=-P\partial_r\log(\varrho c)+Ac\sin\beta+\varrho\beta_\theta,\nonumber\\
 e V^\theta&=-Q\partial_\theta\log(\varrho b)+Ab\cos\beta-\varrho\beta_r .
\end{align}
Mixed second derivatives of $\beta$ cancel in the divergence. Define
\begin{equation}
\begin{aligned}
H={}&4\Lambda+\frac{2}{e}\big\{\partial_r[P\partial_r\log(\varrho c)]\\
 &+\partial_\theta[Q\partial_\theta\log(\varrho b)]\\
 &-(Ac)_{,r}\sin\beta-(Ab)_{,\theta}\cos\beta\big\}.
\end{aligned}\label{s5:threadH}
\end{equation}
Both direct contraction in Eq.~(\ref{s2:tau}) and the divergence in Eq.~(\ref{s2:boundary}) yield
\begin{equation}
 \tau[\bar e,\bar\omega]=H+\frac{2}{bc}X\beta .
 \label{s5:threadtau}
\end{equation}
The selection problem in Eq.~(\ref{s5:selection}) therefore reduces to $Xs=0$ and $X\beta=bc(s-H)/2$. The same reduction holds for nonrotating time $k$ on its timelike region, using $\Phi$ in place of $\varphi$ and evaluating $A,W,D$ in the adapted coordinates. In either case $AD=\varrho$.

\begin{figure*}[t]
\centering
\includegraphics[width=\textwidth]{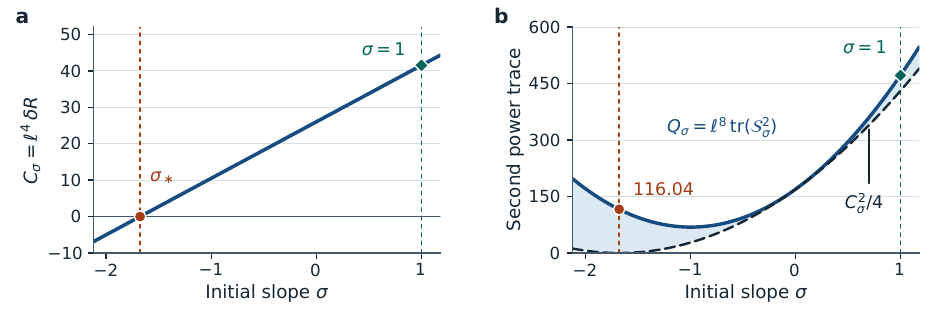}
\caption{Boyer--Lindquist profiles at the equatorial event $r=2\ell$, with $r_+=\ell$ and $a=\ell/4$. The guides mark $\sigma_*$ (circles) and $\sigma=1$ (diamonds). \textbf{a} At $\sigma_*$ the Ricci-scalar variation vanishes. \textbf{b} The gap between $Q_\sigma$ (solid) and $C_\sigma^2/4$ (dashed) is positive for every nonzero slope and equals $116.04$ at $\sigma_*$ to two decimal places}\label{fig:response}
\end{figure*}

\begin{theorem}[exact local finite-spin vacuum]\label{s5:varyingseedtheorem}
Choose $(K,\varphi)$ or $(k,\Phi)$ in Eq.~(\ref{s5:thread}). Near an exterior equatorial point $(p_0,\pi/2)$ where the chosen generator is timelike, prescribe real analytic data $\beta=0$, $s=s_0(r)$ on the equator with $s'_0(p_0)\ne0$. For all sufficiently small $|\alpha|/\ell^2$ there exists a real stationary, axisymmetric, circular vacuum pair on a common neighborhood, analytic jointly in position and coupling. At $\alpha=0$ the metric is Kerr--AdS. The computed torsion scalar equals $s_0$ on the initial segment and has nonzero gradient on a smaller common neighborhood.
\end{theorem}

\begin{proof}
First consider the limiting pair. Label each characteristic by the radius $p$ at which it meets the equator. Its radius $R$ and angle $B=\beta(R,\theta)$ satisfy
\begin{equation}
\begin{gathered}
R_{,\theta}=\frac{X^r}{X^\theta},\qquad
 B_{,\theta}=\frac{bc[s_0(p)-H]}{2X^\theta},\\
 (R,B)|_{\theta=\pi/2}=(p,0).
\end{gathered}\label{s5:threadflow}
\end{equation}
Initially $X^\theta=-\Delta'/(2\Delta)\ne0$ and $R_{,p}=1$. The analytic flow is locally invertible, with $s=s_0(p(r,\theta))$.

For the coupled system use Gaussian coordinates $(x,y)$ on the Kerr--AdS orbit space, with $x=0$ on the equator, $y=r$ there and the positive normal pointing toward decreasing $\theta$. Write $\phi$ for the azimuth adapted to the chosen time. For the unknown metric let
\[
 \begin{gathered}
 g=\mathrm dx^2+\gamma_{ab}\mathrm dz^a\mathrm dz^b,\\
 (z^a)=(y,t,\phi),\quad \gamma_{yI}=0,
 \end{gathered}
\]
where $I,J\in\{t,\phi\}$ and $a,b$ now denote indices on an $x$-slice. In Eq.~(\ref{s5:thread}) take meridional legs $(\mathrm dx,c\,\mathrm dy)$ with $c^2=\gamma_{yy}$, $A^2=-\gamma_{tt}$, $W=\gamma_{t\phi}/A^2$ and $D^2=\gamma_{\phi\phi}+A^2W^2$. On the initial curve the background legs are $(-c_{\rm BL}\mathrm d\theta,b_{\rm BL}\mathrm dr)$. A joint rotation $R_{12}(\delta)$ of coframe and connection replaces $\beta$ by $\beta-\delta$, so $\delta=\pi/2$ gives the initial angle $-\pi/2$ in this gauge.

For the rest of the proof $s$ denotes the unknown scalar at coupling $\alpha$. Put $u=\log(AD/\ell)$, $X^x=u_y-c\cos\beta/D$ and $X^y=-u_x+\sin\beta/D$. In addition to $T^0=\mathrm de^0$, the torsion forms are
\begin{equation}
\begin{aligned}
T^1&=-c\beta_x\,\mathrm dx\wedge\mathrm dy,\\
 T^2&=(c_x-\beta_y)\,\mathrm dx\wedge\mathrm dy,\\
 T^3&=(\mathrm dD-\sin\beta\,\mathrm dx-c\cos\beta\,\mathrm dy)
                 \wedge\mathrm d\phi.
\end{aligned}
\end{equation}
By Eqs.~(\ref{s2:spincheck}) and (\ref{s2:tau}), the only meridional row is $(X^x,X^y)$ and $\tau=H_0+2X\beta/c$. Here $H_0$ denotes the torsion contraction with $\beta_x=\beta_y=0$, holding the angle, metric and first metric derivatives fixed. Since $X^x=u_y=\Delta'/(2\Delta)>0$ on the background equator, the spin equation and $s=\tau$ determine the normal derivatives,
\begin{equation}
\begin{aligned}
s_x&=-X^y s_y/X^x,\\
 \beta_x&=[c(s-H_0)/2-X^y\beta_y]/X^x.
\end{aligned}\label{s5:exact_transport}
\end{equation}

Let $E_{\mu\nu}$ be the residual of Eq.~(\ref{s2:mixed}) with its first index lowered, before division by $f$. Eq.~(\ref{s5:exact_transport}) makes the residual symmetric and expresses its source analytically in terms of $\gamma,\partial\gamma,s,\beta,s_y,\beta_y$. Reversing $(t,\phi)$ acts on the coframe by $\mathrm{diag}(-1,1,1,-1)$ and conjugates the connection by the same matrix. Hence $E_{iI}=0$ for $i=x,y$.

The two remaining constraints are $E_{xx}=E_{xy}=0$. Put $L_{ab}=\partial_x\gamma_{ab}/2$, $L=\operatorname{tr}_\gamma L$ and $p_{ab}=L_{ab}-\gamma_{ab}L$. The Gauss and Codazzi identities give
\[
 \begin{aligned}
 2G_{xx}&=-R[\gamma]+L^2-L_{ab}L^{ab},\\
 G_{xa}&=D^b p_{ba},
 \end{aligned}
\]
where $D^b$ denotes the covariant derivative on the slice with the index raised by $\gamma$. Denoting the background equatorial data by a superscript $0$, choose
\begin{equation}
\begin{aligned}
\gamma_{IJ}&=e^v\gamma^0_{IJ},& \gamma_{yy}&=\gamma^0_{yy},\\
 p_{IJ}&=p^0_{IJ},& p_{yy}&=p^0_{yy}+w.
\end{aligned}
\end{equation}
On the timelike hypersurface $x=0$ take $s=s_0(y)$ analytic with $s'_0(p_0)\ne0$. The principal terms in $R[\gamma]$ and $D^b p_{by}$ are $-2\gamma^{yy}v''$ and $\gamma^{yy}w'$. Neither derivative enters the source. The four tangential metric equations act on $H=\partial_x^2\gamma$ through $-f(H-\gamma\operatorname{tr}_\gamma H)/2$, preserving $H_{yI}=0$.

Write $h=\gamma_x$, $j=\gamma_y$. The data, unknown derivatives and coefficients for the three inversions are
\[
\begin{gathered}
 x=0:\quad(s,\beta)=(s_0,-\pi/2),\quad
 (v,v',w)|_{p_0}=0,\\
\begin{array}{lll}
 E_{xx}=E_{xy}=0 &(v'',w') & f\gamma^{yy} I_2\\
 \text{Eq.~(\ref{s5:exact_transport})} &(s_x,\beta_x)& X^x I_2\\
 E_{ab}=0& h_x & f,\ -f/2
\end{array}\\
 \gamma_x=h,\qquad j_x=h_y .
\end{gathered}
\]
The last two coefficients are the eigenvalues on the trace and trace-free parts. For the constraints, first eliminate $s_x,\beta_x$ by Eq.~(\ref{s5:exact_transport}). The resulting equatorial ordinary differential system for $(v,v',w)$ is analytic. At $\alpha=0$ uniqueness gives $v=w=0$. Analytic dependence keeps $X^x$ and $f$ positive on a smaller common domain.

Along the equator $u=u^0+v$ and $p^y{}_y=-u_x$. Thus $X^x=\Delta'/(2\Delta)+v'$ and $X^y=\gamma^{yy}p_{yy}-1/D$. The background equator is totally geodesic, so $p^0_{yy}=0$. At $P_0$ with $y=p_0$ this gives $s_x=s'_0(p_0)/(DX^x)\ne0$. The pair therefore breaks equatorial reflection, even though this derivative alone does not decide the symmetry of the metric.

The normal system for $(\gamma,h,j,s,\beta)$ uses only first $y$ derivatives. Initially $h=2p-\gamma\operatorname{tr}_\gamma p$ and $j=\gamma_y$. Since $(j-\gamma_y)_x=0$, the latter relation persists. Cauchy--Kowalevski gives joint analyticity with $\alpha$ as an additional tangential variable. The spatial normal $x$ supplies no time evolution or stability statement. For a related Einstein constraint construction see Ref.~\cite{dahiaromero}. On a compact subpatch, a bound $M_0$ for the fields and required derivatives on a complex disk $|\alpha|\le b_0$ gives Taylor remainder $M_0t^{n+1}/(1-t)$ or less after order $n$, $t=|\alpha|/b_0<1$. The radius $b_0$ is unquantified.

To propagate the initial constraints, retain the undivided residual $E$. A diffeomorphism generated by $\xi$ varies the flat connection by $D(\iota_\xi\omega)$, whose contribution vanishes by the spin equation. Since $s=\tau$, the symmetric coframe residual pairs with $\mathcal L_\xi g$. Integration by parts gives $\nabla^\mu E_{\mu\nu}=0$~\cite{hohvar} for the undivided residual. When $E_{ab}=0$, writing $M_a=E_{xa}$ and $C=E_{xx}$ reduces this identity to $\partial_xM_a+LM_a=0,\qquad \partial_x C+LC=-D^aM_a$.
Both $M_a$ and $C$ vanish initially and hence throughout the patch. At $\alpha=0$ uniqueness recovers Kerr--AdS with the limiting threading pair. Continuity keeps $\mathrm ds\ne0$ on a smaller common neighborhood.
\end{proof}

\subsubsection*{Invariant curvature response}

For Boyer--Lindquist time and \(\ell=r_+=1\), take \(a=1/4,\ m=17/16,\ p_0=2\) and \(s_0(p)=p-1\). At \(r=2,\theta=\pi/2\), \(A=2\), \(X^r=-15/\sqrt{257}\), \(X^\theta=-273/257\) and \(H=209/32\). In the original coordinates the limiting pair gives
\begin{equation}
\begin{gathered}
\beta_r=0,\qquad \beta_\theta=\frac{59\sqrt{257}}{364},\\
 \tau=1,\qquad s_r=1,\qquad s_\theta=-\frac{5\sqrt{257}}{91}.
\end{gathered}\label{s5:threadpoint}
\end{equation}

Here $q(1)=-13/2$ and $\bar V^i\partial_i s=-45147/11648$. Eqs.~(\ref{s5:source}) and (\ref{s5:trace}) yield $\ell^4\delta R=-\ell^4\operatorname{tr}\mathcal S=120859/2912$, where $\delta R=(DR)_{\bar g}[h_1]$. For $\epsilon=\alpha/\ell^2$ the diagnostic is $\mathcal D=(120859/2912)^2\epsilon^2+O(\epsilon^3)$, with remainder $o(\epsilon^2)$ for a merely $C^2_{\rm loc}$-differentiable continuation. Appendix~\ref{app:verification} checks the source and the coupled spatial series.

For $\ell^2s_0(p)=1+\sigma(p/\ell-2)$, Eq.~(\ref{s5:threadflow}) leaves the scalar value, angle and first angle derivatives fixed at the benchmark and multiplies $\mathrm ds$ by $\sigma$. In \panelref{response}{a}, the line $C_\sigma=\ell^4\delta R=26+(45147/2912)\sigma$ crosses zero at \mbox{$\sigma_*=-75712/45147$}. At this slope $\ell^8\operatorname{tr}(\mathcal S_{\sigma_*}^2)=473054134241/4076503218$ remains positive. The cancellation is isolated along the equator since $\ell^5\partial_r\delta R\simeq-53.25081$ there (Appendix~\ref{app:verification}).

At $P_0=(p_0,\pi/2)$ the initial conditions $v=v'=w=0$ fix $\gamma$, $\partial_y\gamma$ and $p_{ab}$, hence $\partial_x\gamma$, independently of $\alpha$. The prescribed scalar and angle, their tangential derivatives and Eq.~(\ref{s5:exact_transport}) fix the torsion tensor and scalar gradient there. Eq.~(\ref{s2:mixed}) therefore gives $\mathcal K(P_0)=\alpha\mathcal S(P_0)/(1+2\alpha s_0(p_0))$. In the first profile, for either time choice,
\begin{equation}
\begin{gathered}
\ell^2[R(g_\alpha)(P_0)-4\Lambda]=C\frac{\epsilon}{1+2\epsilon},\\
 C_K=\frac{120859}{2912},\qquad C_{K_\infty}=\frac{362801}{8736}.
\end{gathered}\label{s5:marked-exact}
\end{equation}
For $K_\infty$, $A^2=928/225$ and $\ell^4\bar V^i\partial_i s=-135665/34944$ at $P_0$. This pair has the time lift required at infinity. The difference $C_{K_\infty}-C_K=1/39$ distinguishes the two choices of parallel time at the marked event. For sufficiently small nonzero $\alpha$, either response excludes every Kerr--AdS metric at fixed $\ell$.

For the second Boyer--Lindquist profile, \mbox{$R(g_\alpha)(P_0)=4\Lambda$} holds exactly. At this event \mbox{$\mathcal K^\mu{}_\nu=R^\mu{}_\nu-\Lambda\delta^\mu{}_\nu$}, which gives the invariant difference
\[
\begin{aligned}
 &\ell^4(R_{\mu\nu}R^{\mu\nu}-4\Lambda^2)\big|_{P_0}\\
 &\qquad=\ell^4\operatorname{tr}(\mathcal K(P_0)^2)\\
 &\qquad=\frac{473054134241}{4076503218}
       \left(\frac{\epsilon}{1+2\epsilon}\right)^2.
\end{aligned}
\]

For Boyer--Lindquist time, \panelref{response}{b} separates $Q_\sigma=\ell^8\operatorname{tr}(\mathcal S_\sigma^2)$ into $C_\sigma^2/4$ and the shaded gap. By Eq.~(\ref{app:sourcecomp}), the trace-free part of $\mathcal S_\sigma$ scales with $\sigma$. Since $\mathcal K$ and the mixed Ricci tensor have the same trace-free part,
\[
\begin{aligned}
\ell^4(R_{\mu\nu}R^{\mu\nu}-R^2/4)_{P_0}
 &=\Big(\tfrac{\epsilon}{1+2\epsilon}\Big)^2
 (Q_\sigma-C_\sigma^2/4),\\
 Q_\sigma-C_\sigma^2/4&=\frac{2799136889}{67837952}\,\sigma^2 .
\end{aligned}
\]
Thus the gap detects a non-Einstein metric at $P_0$ for each fixed $\sigma\ne0$ and sufficiently small nonzero coupling. The curves include the limit \mbox{$\sigma=0$}.

\subsection{Obstructions to extending the threading pairs}\label{s5:globaltest}

On the Kerr--AdS background, the normalized time field of either threading pair is parallel. For Boyer--Lindquist time define $f_K=-\bar g(K,K)$ and $S^\rho{}_\mu=T^\rho{}_{\mu\nu}K^\nu$. Parallelism implies $2f_K\nabla^\Gamma K=K\otimes\mathrm df_K$, which precludes a continuous connection at a simple zero with $K\ne0$. More explicitly, $\bar e(K)=\sqrt{f_K}\hat e_0$, $\mathcal L_K\bar e=0$ and $\bar\omega(K)=\bar\omega\hat e_0=0$. Cartan's equation gives
\begin{align}
2f_K S^\rho{}_\mu&=K^\rho\partial_\mu f_K,\label{s5:globalidentity}\\
 \mathcal I_K&=\bar g_{\rho\sigma}\bar g^{\mu\lambda}S^\rho{}_\mu S^\sigma{}_\lambda\nonumber\\
 &=-\bar g^{-1}(\mathrm df_K,\mathrm df_K)/(4 f_K).\label{s5:globalnorm}
\end{align}
At fixed nonpolar latitude $f_K=(\Delta-a^2\delta\sin^2\theta)/\Sigma$ has a unique zero $r_s>r_+$ because $\Delta$ increases from zero to infinity. There $\partial_r f_K=\Delta'/\Sigma>0$, so $\mathcal I_K\to-\infty$ from the timelike side for every smooth $\beta$. Even an analytic continuation outside the threading family would preserve Eq.~(\ref{s5:globalidentity}) and would require $K\otimes\mathrm df_K=0$ at $r_s$. In the asymptotically flat Kerr case, Coley \textit{et al.}~\cite{coley} found a related equatorial divergence in the axial torsion invariant of their Eq.~(72b).

For nonrotating time $k$, the same identities hold with $f_k=-\bar g(k,k)$. At the nonpolar horizon $f_k<0$, while $f_k>0$ for large $r$. The unique zero outside the horizon is simple since
\[
 \frac{\Xi\Sigma f_k}{r\delta}
 =\frac{\Sigma}{r}(1+r^2/\ell^2)-\frac{2m\delta}{\Xi}
\]
has strictly positive second radial derivative $6r/\ell^2+2a^2\cos^2\theta/r^3$. Both choices of time therefore encounter a stationary limit outside the horizon.

At a horizon pole use $\mathrm dv=\mathrm dt+(r^2+a^2)\mathrm dr/\Delta$ and $\mathrm d\tilde\varphi=\mathrm d\varphi+a\Xi\,\mathrm dr/\Delta$. With $K=\partial_v$ and $Z_r=\partial_r|_{v,\tilde\varphi,\theta}$, Eq.~(\ref{s5:globalidentity}) gives
\begin{equation}
 \mathrm dv[T(Z_r,K)]
 =\frac{\partial_r f_K}{2 f_K}
 =\frac{\Delta'}{2(\Delta-a^2\delta\sin^2\theta)}-\frac r\Sigma .
 \label{s5:globalingoing}
\end{equation}

Along either $\theta=(r-r_+)/\ell$ or $\pi-\theta=(r-r_+)/\ell$, this component diverges as $1/[2(r-r_+)]+O(1)$.

At fixed exterior radius use $Z=\vartheta e^{i\varphi}$, with $(\vartheta,\epsilon)=(\theta,+1)$ in the north and $(\pi-\theta,-1)$ in the south. In the parallel frame obtained by $e^{\varphi J_{23}}R_{12}(\beta)$, the complex spatial leg has radial coefficient $bZ\sin\beta/\vartheta$. Its $\mathrm dZ,\mathrm d\bar Z$ coefficients are $(h+d)/2,(h-d)e^{2i\varphi}/2$, where $h=\epsilon c\cos\beta$ and $d=D/\vartheta$ tends to the polar value of $c$. Smoothness requires the radial coefficient to be $Z$ times a smooth function of $r,\vartheta^2$ and $h-d$ to vanish quadratically. Conversely these conditions, together with $W=O(\vartheta^2)$ and the even metric coefficients, give smooth legs. Thus polar regularity is equivalent to
\begin{equation}
\begin{gathered}
\sin\beta=\vartheta B_\epsilon(r,\vartheta^2),\\
 \cos\beta(r,0)=\epsilon,\qquad B_\epsilon\ \text{smooth}.
\end{gathered}\label{s5:globalaxis}
\end{equation}

Any analytic continuation of the first benchmark profile along the connected equatorial ray preserves $\ell^2s(r,\pi/2)=r/\ell-1$ and therefore violates decay. In units $\ell=1$, Eq.~(\ref{s5:threadflow}) also gives $\beta_\theta/r^2\to-1/4$ on this ray. In formal expansions the decay condition of Sec.~\ref{s5:boundaryrank} applies coefficientwise.

The boundary mismatch is independent of this profile. Both threading pairs have vanishing trace components along the two Killing directions. In the round frame at infinity $R^2=(r^2\delta+a^2\sin^2\theta)/\Xi$ and $(\sin\Theta,\cos\Theta)\to(\sin\theta,\sqrt\Xi\cos\theta)/\sqrt\delta$ at fixed latitude. Since $\mathrm dv_{\rm ref}(K_\infty)=1$, the massless reference in Eq.~(\ref{s3:trace}) gives
\begin{equation}
 \frac{V(K_\infty)}{R}=0,\qquad
 \frac{V_{\rm ref}(K_\infty)}{R}=-\frac{2}{\ell^2}.
 \label{s5:globalboundary}
\end{equation}

This mismatch persists along paths approaching either pole for both threading pairs. Section~\ref{s6:lift} gives a further obstruction for $K$ even if a smooth extension leaves the threading family.

\subsection{Boundary data and rigidity at finite coupling}\label{s5:boundaryrank}

Let $k=K_\infty$ denote nonrotating time translation and $R$ the round radius at infinity. Consider a $k$-invariant pair satisfying the limiting spin equation for $s$, or the exact spin equation at $\alpha\ne0$ with $s$ replaced by $\tau$. Wherever $k\ne0$, including where it is null, the quotient $Q=TM/\langle k\rangle$ carries an endomorphism $A_k$ with
\begin{equation}
\begin{gathered}
A_k[Y]=[T(k,Y)+V(k)Y],\\
 \operatorname{tr} A_k=2V(k),\qquad \mathrm ds\circ A_k=0.
\end{gathered}\label{s5:boundaryendom}
\end{equation}

Brackets denote quotient classes. On $TM$ the map $Y\mapsto T(k,Y)+V(k)Y$ has trace $3V(k)$ and acts by $V(k)$ on the line spanned by $k$. The last identity follows from Eq.~(\ref{s2:spincheck}) since $\mathrm ds(k)=0$.

Assume a connected exterior and uniform decay, $\sup_{S^2}|s(R,\cdot)|\to0$. For the massless AdS reference of Sec.~\ref{sec:spherical}, Eq.~(\ref{s3:spinrows}) gives eigenvalues $\Lambda R/3,\Lambda R/2,\Lambda R/2$. The corresponding asymptotic condition is
\begin{equation}
 R^{-3}\det A_k\longrightarrow \Lambda^3/12 .
 \label{s5:boundarydet}
\end{equation}

If Eq.~(\ref{s5:boundarydet}) holds along even one ray, $A_k$ is invertible on an open patch. An analytic scalar must then be constant throughout the exterior, hence zero. For smooth fields, a uniform positive lower bound on $R^{-3}|\det A_k|$ for $R>R_0$ suffices to force $s=0$ on that entire region. In vacuum, Eq.~(\ref{s2:mixed}) then gives an \emph{Einstein collar}, an open end with $R_{\mu\nu}=\Lambda g_{\mu\nu}$.

To compare rotating solutions with an AdS vacuum, I select the leading torsion of the massless pair of Sec.~\ref{sec:spherical}. This fixes the asymptotic connection data used in the charge comparison of Sec.~\ref{s6:physical}. The conformal metric alone does not select this sector. Set $z=\ell/R$ and choose advanced time $v$ with $k=\partial_v$. Take component suprema in a finite atlas of regular compactified charts covering both polar caps and the intervening belt. In common gauges require $\widetilde e=z\bar e$ and $\widetilde e_{\rm ref}$ to have the same nondegenerate four-dimensional limit, including the $\mathrm dz$ components, and impose
\begin{equation}
 z\,\mathrm d\widetilde e=o(1),\qquad
 z(\bar\omega-\omega_{\rm ref})=o(1) .
 \label{s5:boundaryjet}
\end{equation}

For exact vacua these conditions apply to the actual fields. The boost in Eq.~(\ref{s3:conformal}) contributes $\mathrm dz/z$ and amplifies angular generators by at most $O(z^{-1})$, so $z\omega_{\rm ref}$ is bounded. Matching is preserved by a common regular Lorentz transformation with bounded first derivatives, acting on both coframes and connections. Use common smooth charts with bounded Jacobians and inverses, preserving $k$, the axial period and the normalization of $R$. A rescaling $z^{\prime}/z\to c>0$ changes the limit of $\det(zA_k)$ by $c^3$ at fixed $k$. Cartan's equation gives
\begin{equation}
\begin{aligned}
zT^\rho{}_{\mu\nu}
 &=\widetilde E_a{}^\rho
 [z\,\mathrm d\widetilde e^a+(z\bar\omega^a{}_b)\wedge\widetilde e^b]_{\mu\nu}\\
 &\quad-\delta^\rho_\nu\partial_\mu z+\delta^\rho_\mu\partial_\nu z .
\end{aligned}
\end{equation}

Thus $z(T-T_{\rm ref})=o(1)$ and $z(A_k-A_{k,\rm ref})=o(1)$ uniformly. Boundedness of $zA_{k,\rm ref}$ and $R^{-3}\det A_k=\ell^{-3}\det(zA_k)$ give Eq.~(\ref{s5:boundarydet}). Full coframe matching with Eq.~(\ref{s5:boundaryjet}) also implies uniform scalar decay. Indeed, Eq.~(\ref{s2:tau}) contracts two factors of $zT$ with $\widetilde g=z^2g$ and its inverse, and the limiting contraction agrees with the zero-scalar reference.

The conformal coframe alone does not fix the determinant. Appendix~\ref{app:weakcontrol} gives a zero-scalar pair with that coframe for which the normalized determinant tends to zero on a prescribed nonpolar, off-equatorial ray. For a smooth departure, $\det A_k=0$ wherever $\mathrm ds\ne0$, and every scalar derivative vanishes at the interface.

\noindent\textbf{Corollary (analytic continuation).}
At sufficiently small nonzero coupling, neither benchmark of Sec.~\ref{s5:unitseed} admits a connected $k$-invariant vacuum continuation with the above matching and real-analytic $\mathcal D[g]$.

\noindent\textit{Proof.} The Einstein collar gives $\mathcal D=0$ on an open set. Analyticity propagates this equality to $P_0$, where the first or second power trace is nonzero. This contradiction uses no analyticity of the connection.\hfill$\square$

\begin{figure*}[t]
\centering
\includegraphics[width=\textwidth]{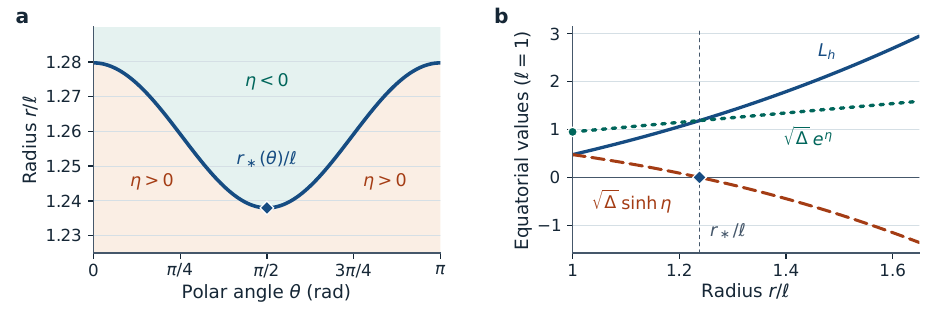}
\caption{Boost branches of the zero-scalar reference at $r_+=\ell=1$, $a=1/4$. \textbf{a} The sign of $\eta$ changes at the minimum $r_*(\theta)$ of $P$. Diamonds mark the equatorial crossing. \textbf{b} At the crossing $\sqrt\Delta\sinh\eta$ (dashed) vanishes and $L_h=\sqrt\Delta\cosh\eta$ (solid) meets $\sqrt\Delta\,e^\eta$ (dotted). The dot marks the latter's horizon limit, approximately $0.950665$}\label{fig:boost}
\end{figure*}

\section{A global Kerr--AdS pair, exterior rigidity and charges}\label{sec:globalresults}

\subsection{A regular Kerr--AdS pair with vanishing scalar}\label{s5:globalcontrol}

\begin{theorem}[global Kerr--AdS reference]\label{s5:globalKerrcontrol}
Fix $r_+,\ell>0$ and set $2mr_+=(r_+^2+a^2)(1+r_+^2/\ell^2)$. For sufficiently small $|a|/\ell$ at fixed $r_+/\ell$, and in a neighborhood of $(r_+/\ell,a/\ell)=(1,1/4)$, Kerr--AdS admits a real stationary axisymmetric pair with $\tau=0$. The pair extends smoothly across the future horizon and both poles, matches the full conformal coframe and satisfies Eq.~(\ref{s5:boundaryjet}) uniformly and solves the vacuum equations for every $\alpha$.
\end{theorem}
\begin{proof}
In Eq.~(\ref{s5:twocoframe}) set $\gamma=0$ and keep the Cartesian spin connection zero. Evaluate the spherical basis at $(q,\Phi+\psi)$, where
\[
\begin{aligned}
(\sin q,\cos q)&=(\sin\theta,\sqrt\Xi\cos\theta)/\sqrt\delta,\\
\psi'&=\frac{2mar}{(r^2+a^2)\Delta},\qquad \psi(\infty)=0 .
\end{aligned}
\]
Rapidity and phase derivatives cancel from the meridional trace $V_i=E_a{}^\nu\partial_\nu e^a{}_i-\partial_i\log e$. This gives $eV^r=F_b\cosh\eta-G_b$ and $eV^\theta=J_b$, with
\begin{equation*}
\begin{aligned}
F_b&=N(\rho\sqrt\Xi/\delta+c\sin q),\\
 G_b&=\frac{\sin\theta}{2\Xi}(\Delta'+\Delta\,\partial_r\log\Sigma),\\
 J_b&=Nb\cos q-\frac{\delta\sin\theta}{\Xi}\partial_\theta
      \log(\sqrt{\Sigma\delta}\sin\theta).
\end{aligned}
\end{equation*}
Since the Ricci scalar is $4\Lambda$, Eq.~(\ref{s2:boundary}) reduces $\tau=0$ to $\partial_r(eV^r)=D$, where $D=2\Lambda e-\partial_\theta J_b$ and $e=\Sigma\sin\theta/\Xi$. With $r_*(\theta)$ a radial minimum of the primitive $P$, choose
\begin{equation*}
\begin{aligned}
P&=\frac{G_b-F_b+\int_{r_+}^r D(u,\theta)\,\mathrm du}{\sin\theta},\\
 \cosh\eta&=1+\frac{P(r,\theta)-P(r_*,\theta)}{F_b/\sin\theta}.
\end{aligned}
\end{equation*}
The quotients by $\sin\theta$ extend smoothly in $\cos\theta$ because $Nb=1$ on the axis and $J_b/\sin^2\theta$ is regular there. A global minimum ensures $\cosh\eta\ge1$. For a nondegenerate minimum the factorization $P(r,\theta)-P(r_*,\theta)=(r-r_*)^2 H_*(r,\theta)$
has $H_*>0$ smooth near $r_*$. The smooth branch is
\[
 \eta=2\operatorname{arsinh}\!\left[
 (r_*-r)\sqrt{\frac{H_*}{2(F_b/\sin\theta)}}\right].
\]
The sign of $\eta$ changes from positive to negative at $r_*(\theta)$, with $r_*/\ell\simeq1.238$ on the equator in \panelref{boost}{a}.

At zero spin, $P=r(1-\sqrt h)^2+\mathrm{const.}$ has a unique minimum at $h=1$, where $P_{rr}=r(h')^2/2>0$. Uniformly for small spin, $J_b=O(1)$ and $G_b/\sin\theta=3r^3/(\Xi\ell^2)+O(r)$, so $P=r^3/(\Xi\ell^2)+O(r^2)$. All minima thus lie in a common compact radial interval. Continuity in $\sqrt{r-r_+}$ up to the horizon preserves the strict gap away from the minimum, and smooth dependence in the interior preserves strict convexity near it.

At the benchmark $r_+=\ell=1$, $a=1/4$, set $u=r_+/r$ and $x=\sqrt{1-u}$. Here $\Delta'(1)=4$. For $L=xu^2P_r$, Appendix~\ref{app:radialcertificate} gives $L<-0.168$ on $x\le3/8$, $L_x>3.20$ on $3/8\le x\le9/16$ and $L>0.278$ on $x\ge9/16$, uniformly in latitude. Hence the minimum is unique and nondegenerate. Factoring $x^2$ from the rescaled horizon function leaves positive denominators on the compact square, so these strict signs persist for nearby parameters.

For the future horizon, introduce $\mathrm dv=\mathrm dt+H_t\,\mathrm dr$ and $\mathrm d\Phi_{\rm in}=\mathrm d\Phi+H_\Phi\,\mathrm dr$, with $H_t=(r^2+a^2)/\Delta$ and $H_\Phi=a(1+r^2/\ell^2)/\Delta$. The phase derivative in this chart is $\psi'-H_\Phi=-a/(r^2+a^2)$ and $\Omega H_t-H_\Phi=-a\Xi\Sigma/\mathcal A$. In $\cosh\eta$ the unit term cancels the contribution from $-F_b$ in $P$. Thus $L_h=\sqrt\Delta\cosh\eta$ is smooth and the gap at the minimum gives $L_h(r_+,\theta)>0$. Near the horizon $e^\eta\sqrt\Delta=L_h+\sqrt{L_h^2-\Delta}$. Although $\eta$ diverges, $\sqrt\Delta\,e^\eta\to2L_h(r_+,\theta)$. On the equator this limit is about $0.950665$ in benchmark units (\panelref{boost}{b}). Both $N/\sqrt\Delta$ and $b\sqrt\Delta$ are smooth and positive. Since $b^2-N^2H_t^2=-\Sigma a^2\sin^2\theta/\mathcal A$, both null forms $e^{\pm\eta}[N\,\mathrm dv+(\pm b-NH_t)\,\mathrm dr]$ are regular, with nondegenerate radial block $Nb>0$.

On either cap use $\sigma(\cos\Phi_{\rm in},\sin\Phi_{\rm in})$ with $\sigma=\sin\theta$. The transverse angular coefficients $c\cos q/\cos\theta=c\sqrt{\Xi/\delta}$ and $\rho/\sigma$ differ by $\sigma^2$ times a smooth function of $r,\sigma^2$. Also $\rho\mathbf e_\phi$ vanishes smoothly on the axis. Thus the angular legs are regular even at the horizon poles, with elementary flatness for period $2\pi$ and identity Lorentz transitions.

At infinity use $R\cos\Theta=r\cos\theta$, $R\sin\Theta=\sqrt{r^2+a^2}\sin\theta/\sqrt\Xi$, $z=\ell/R$ and $v_{\rm ref}=t+\ell\arctan(R/\ell)$. Then $q-\Theta=O(z^2\sin\theta)$ uniformly through both caps. The rescaled denominators are positive, so the Laurent expansions can be differentiated in latitude. In particular, $J_b=\cos\theta[j_0(\cos^2\theta)+O(r^{-2})]$, $F_b/\sin\theta=2r^2/(\ell\sqrt{\Xi\delta})+O(1)$ and $D/\sin\theta=-6r^2/(\Xi\ell^2)+c_1(\cos^2\theta)+O(r^{-2})$. The primitive contains no logarithm. It gives $\cosh\eta=R/(2\ell)+O(R^{-1})$, hence $e^\eta/z=1+O(z^2)$ on the outer branch.

To compare the coframes, first remove $\psi=O(z^4)$ and align the $q$ and $\Theta$ bases. This rotation is $I+O(z^2)$ with differential $O(z)$. Apply the common boost of Eq.~(\ref{s3:conformal}), which amplifies the connection difference by at most $O(z^{-1})$. Substituting $\mathrm dt=\mathrm dv_{\rm ref}+\ell\,\mathrm dz/(1+z^2)$, $zN=1+O(z^2)$ and $zb\,\mathrm dr=[-\ell+O(z^2)]\mathrm dz+O(z)\mathrm d\Theta$ gives the limiting conformal null and angular legs $\mathrm dv_{\rm ref}$, $\mathrm dv_{\rm ref}+2\ell\,\mathrm dz$, $\ell\,\mathrm d\Theta$ and $\ell\sin\Theta\,\mathrm d\Phi$. Their Cartesian combinations have bounded derivatives in the cap charts. This proves the full matching of Sec.~\ref{s5:boundaryrank}. The implicit minimum and the signed branch are analytic, as are the fields in regular interior, horizon and polar charts. Finally $F(0)=-2\Lambda$ and $F_\tau(0)=1$ give the exact vacuum equations.
\end{proof}

\subsubsection*{Comparison with a published Kerr--(A)dS tetrad}

The leading spacetime torsion distinguishes pairs with the same scalar. For the normalized nonrotating time $k$ and $2\pi$-periodic axial generator $M$, matching requires $V(k)/R\to -2/\ell^2$ and $V(M)/R\to0$. On $Q$ of Sec.~\ref{s5:boundaryrank}, define
\[
 C_k[Y]=[T(k,Y)]=(A_k-V(k)I)[Y].
\]
This is well defined since $T(k,k)=0$. The reference eigenvalues of $A_k/R$ are $\Lambda/3,\Lambda/2,\Lambda/2$ and $V(k)/R=2\Lambda/3$ for the massless pair. Full torsion matching therefore gives
\[
 \lim_{R\to\infty}R^{-3}\det C_k
 =(-\Lambda/3)(-\Lambda/6)^2=1/(4\ell^6).
\]
The determinant of $A_k$ alone would not fix this limit.

Consider the spacetime components listed in Eq.~(67) of Ref.~\cite{nashed}, with indices $(t,r,\theta,\phi)$. Their contraction gives $V_\phi=-\Omega a\sin^2\theta\,V_t$ in that notation. Identify $k,M$ with independent combinations of the two Killing fields. The only component listed with upper index $2$ is $T^2{}_{12}$ up to antisymmetry. Off the axis, $\mathrm d\theta$ descends to a nonzero covector on $Q$ and $\mathrm d\theta\circ C_k=0$ for every such $k$. Thus $\det C_k=0$, irrespective of the time normalization or the angular shift. Taking the published list as complete, this torsion cannot match the reference. A joint Lorentz transformation preserves the test. A different flat connection for the same metric requires its own comparison.

Near a regular pole, $V_\theta=T^0{}_{02}-T^1{}_{21}-T^3{}_{23}$ must be bounded along a fixed meridian in a smooth cap chart. A nonzero limit of $\theta V_\theta$ would independently exclude a smooth extension.

\subsection{The lift of boundary time}\label{s6:lift}

In a parallel frame $\mathcal J_X E_a=-[X,E_a]$. Thus $\mathcal J_X(Y)=\nabla^\Gamma_YX+T(X,Y)$ is parallel and Lorentz-skew for every symmetry $X$. The lifts of $k$ and $M$ commute~\cite{symmetry}. Since $\mathcal J_M$ is a unit rotation at a regular pole, its Lorentz centralizer gives $\mathcal J_k=c\mathcal J_M+d\star\mathcal J_M$ with real constants $c,d$ on the connected exterior.

Assume uniform torsion matching and $C^1$ conformal metrics with the same four-dimensional boundary value. The leading Levi--Civita term depends only on $\mathrm dz$ and this boundary value. Adding the contorsion gives $z(\Gamma-\Gamma_{\rm ref})\to0$. Since $(\mathcal J_X)^\rho{}_\nu=\partial_\nu X^\rho+X^\mu\Gamma^\rho{}_{\mu\nu}$, the scaled lifts agree in the limit. In the reference Cartesian frame $\mathcal J_{k,\rm ref}=0$ and $\mathcal J_{M,\rm ref}=J_{12}$. Along the positive $x^1$-axis the common radial boost $B$ gives $zBJ_{12}B^{-1}\longrightarrow C=(J_{12}-K_{02})/2\ne0$,
where $J_{12}e_1=e_2$ and $K_{02}$ has positive symmetric entries. Conformal invariance of the bivector dual now gives $cC+d\star C=0$. Since $\star^2=-1$, both constants vanish.

The Boyer--Lindquist threading pair has $\mathcal J_K=0$ and hence $\mathcal J_k=-(a/\ell^2)\mathcal J_M\ne0$. It cannot extend to the matched end while preserving both symmetries. The $k$ threading pair passes this lift test, although Eq.~(\ref{s5:globalboundary}) still obstructs matching within that family. For a matched pair the lift of $k+\Omega_H M$ is $\Omega_H\mathcal J_M$. At a nonextremal bifurcation surface this would have to equal a nonzero boost in the normal plane, which is impossible.

\subsection{Restrictions from the two poles}\label{s6:radialnoglobal}

\begin{theorem}[radial rigidity]\label{s6:radialtheorem}
Consider a smooth real flat pair on Kerr--AdS with $0<|a|<\ell$ and a simple outer horizon. Suppose the pair inherits $k=K_\infty$ and $M$ with zero time lift and unit axial lift, and is regular at both poles. If its computed scalar $s=\sigma(r)$ in Boyer--Lindquist radius satisfies $\overline{\mathcal B}\,\mathrm ds=0$ and tends to zero at infinity, then $s=0$ throughout the exterior.
\end{theorem}
\begin{proof}
On a shell where $\sigma'\ne0$, parametrize a meridian by arclength $\lambda$, with $\partial_\lambda=c^{-1}\partial_\theta$ at fixed $t,\Phi$. The exterior including both axes is simply connected, so a parallel frame exists globally. Write the lifts as $0,J$ and set $A=e(k)$, $B=e(M)$ and $C=e(\partial_\lambda)$. Internal duality in Eq.~(\ref{s2:spin}) gives $\mathrm ds\wedge\mathrm d(e^a\wedge e^b)=0$. Thus the pullback of $\mathrm d(e^a\wedge e^b)$ to the shell vanishes. Its $(\lambda,t,\Phi)$ component gives
\begin{equation}
 (A\wedge B)'=JA\wedge C+A\wedge JC.\label{s6:shellflux}
\end{equation}
The projections of $A\wedge B$ onto the area forms of $\ker J$ and $\operatorname{im}J$ are constant, hence zero since $B=0$ at the poles. The timelike orbit plane therefore projects onto a line in each summand. Write $A\wedge B=\varrho U\wedge P$, where $\varrho=\sqrt{\Delta\delta}\sin\theta/\Xi$, $U$ is a future unit timelike vector in $\ker J$ and $P$ is a unit vector in $\operatorname{im}J$. For a unit $Z\in\ker J$ orthogonal to $U$, write $A=t_0U+dP$ and $C=c_1Z+c_2JP$ with $c_1^2+c_2^2=1$. Comparing mixed bivectors in Eq.~(\ref{s6:shellflux}) gives $U'=P'=0$, $\varrho'=-t_0c_2$ and $d\,c_1=0$.

At both poles $k$ is future timelike, so $t_0>0$ there. The opposite slopes of $\varrho$ force $c_2$ to change sign. A zero of $c_2$ requires $\varrho'=0$, possible only at the equator. There $c_1\ne0$, so $d=0$ in a neighborhood and $k$ is timelike. This requires $r>r_e$, where $\Xi r_e(1+r_e^2/\ell^2)=2m$.

At fixed azimuth the directions $U,P$ depend only on $r$. Align them near the equator by a boost and a rotation commuting with $J$. In axial gauge this adds $W(r)\,\mathrm dr$ to $J\,\mathrm d\Phi$. Dropping this term preserves the radial spin column since the $rr$ density bivector vanishes. By Eqs.~(\ref{s2:boundary}) and (\ref{s2:spin}) the change in the scalar is proportional to $W^{ab}\mathcal B_{ab}{}^r=0$. No derivative of $W$ contributes because of the same antisymmetry and $[W,J]=0$.

This gives the threading pair of Eq.~(\ref{s5:thread}) for $k,\Phi$ with meridional angle $\beta$. Its radial spin condition fixes $\cos\beta=\partial_\theta\varrho/(cA_0)$, where $A_0=\sqrt{-g(k,k)}$. Set $\kappa=a^2/\ell^2$ and $D_0=\Xi r^2(1+r^2/\ell^2)-2mr$. At the equator $A_0=\sqrt{D_0}/(\Xi r)$, $\sin\beta=\epsilon=\pm1$, $\beta_r=0$ and $\beta_\theta=\epsilon(1+\kappa)\sqrt\Delta/(\Xi r A_0)$. Eqs.~(\ref{s5:threadH}) and (\ref{s5:threadtau}) then give
\begin{equation}
\begin{aligned}
\sigma(r)=s_\epsilon(r)&=\frac6{\ell^2}+\frac{4(1+\kappa)}{r^2}\\
 &\quad-\epsilon\frac{D_0'+(1+\kappa)\Delta'}{r^2\sqrt{D_0}},\quad r>r_e.
\end{aligned}\label{s6:radialsheets}
\end{equation}
Both analytic branches tend to $6/\ell^2$, so decay of $\sigma$ forces the open set $\{\sigma'\ne0\}$ to be bounded. If nonempty, this set has a supremum $R_*>r_e$ beyond which $\sigma$ vanishes. One sign in Eq.~(\ref{s6:radialsheets}) occurs on open intervals accumulating at $R_*$. Smoothness forces the value and all derivatives of that branch to vanish at $R_*$. Analyticity would then make it zero on $(r_e,\infty)$, contrary to its nonzero limit.
\end{proof}

Now allow a general smooth invariant scalar satisfying the spin equation. Retain the same lifts and require the pair to be regular through both axes and the future horizon. No regular level arc can join an axis to a nonpolar horizon point. Eq.~(\ref{s6:shellflux}) holds with $C$ the coframe image of a lift of the level tangent commuting with both symmetries. Its orbit component $\xi A+\zeta B$ contributes $\zeta J\mathbin{\cdot}(A\wedge B)$, with no $Z\wedge P$ term. The two area projections again vanish along the arc and $U'=0$. Hence $A\wedge B=\varrho U\wedge P\to0$ as $\varrho\to0$, since $P$ stays on a fixed Euclidean unit circle. This contradicts $e(k+\Omega_H M)\wedge e(M)\ne0$ at a regular nonpolar horizon point. The argument extends to exact vacua with the same lifts, Lorentzian exterior Killing planes, a nonvanishing horizon generator and spacelike $M$ off the axis there.

On a strip with one horizon and a zero outer collar, the scalar must agree at the horizon poles. Otherwise truncate the strip inside the collar. By Sard's theorem choose a nonzero intermediate value regular in the interior and on every boundary segment, avoiding the corner values. Its compact level set has an odd number of horizon endpoints, yet every arc meeting the horizon must return to it. This contradiction leaves closed interior levels unconstrained by the endpoint count.

\subsubsection*{Transport for aligned coframes}

A different argument applies when the radial boost is aligned with the internal spherical basis. One spin row then carries the scalar to infinity even when the metric changes.

\begin{figure*}[t]
\centering
\includegraphics[width=\textwidth]{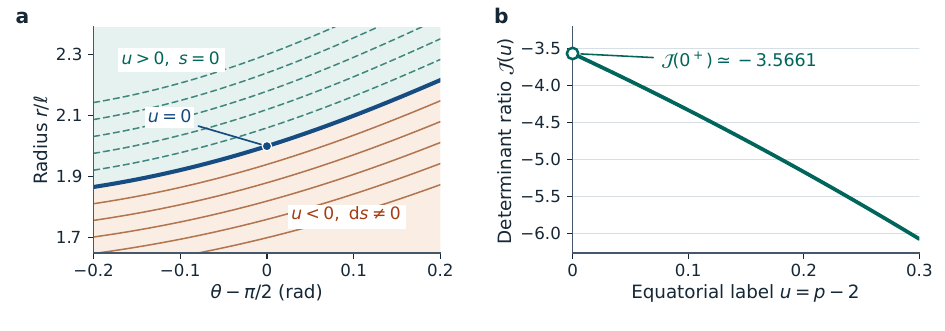}
\caption{Smooth interface for the limiting spin equation on fixed Kerr--AdS at $r_+=\ell=1$, $a=1/4$. \textbf{a} Levels of $u=p-2$ from the original flow in Eq.~(\ref{s5:threadflow}) are spaced by $0.06$. The interface $u=0$ (heavy curve) passes through $r=2$ on the equator (dot). Thin solid curves lie where $\mathrm ds\ne0$ and dashed curves where $s=0$. \textbf{b} On the equator the ratio $\mathcal J=\det A_k/[B_0'(u)^2\sinh\psi]$ has a nonzero right limit (open circle), although $\det A_k=0$ on the interface}\label{fig:interface}
\end{figure*}

\begin{theorem}[transport rigidity with metric backreaction]\label{s6:transporttheorem}
Consider the stationary axisymmetric circular metric in Eq.~(\ref{s5:adm}) on $(r_h,\infty)\times(0,\pi)$ with arbitrary smooth positive $N,b,c,\rho$ and smooth shift $\Omega$. For nonrotating time $k=\partial_t$ and $M=\partial_\Phi$, take a Cartesian parallel coframe
\begin{equation}
\begin{aligned}
e^0&=N\cosh\eta\,\mathrm dt+b\sinh\eta\,\mathrm dr,\\
 \mathbf e&=\mathbf n(N\sinh\eta\,\mathrm dt+b\cosh\eta\,\mathrm dr)\\
 &\quad+c\mathbf e_q\,\mathrm d\theta+\rho\mathbf e_\phi(\mathrm d\Phi-\Omega\,\mathrm dt).
\end{aligned}\label{s6:alignedcoframe}
\end{equation}
Evaluate the unit vectors at $(q(r,\theta),\Phi+\psi(r,\theta))$, with $\eta,\psi,q$ smooth on the free orbits. Suppose $0<q<\pi$ there and $q$ extends continuously to $q(r,0)=0$, $q(r,\pi)=\pi$. If $\{\Omega\ne0\}$ is dense and $\tau\to0$ uniformly at infinity, the exact spin equation at $\alpha\ne0$ forces $\tau=0$ throughout the exterior.

\end{theorem}
\begin{proof} Stationarity and axisymmetry reduce the \((k,M)\) component of Eq.~(\ref{s2:spincheck}) to \(\mathrm d\tau[T(k,M)]=0\). In the parallel gauge, \([k,M]=0\) gives \(e[T(k,M)]=-\partial_\Phi e(k)\). Using \(\partial_\Phi{\bf n}=\sin q\,{\bf e}_\phi\) and \(\partial_\Phi{\bf e}_\phi=-\sin q\,{\bf n}-\cos q\,{\bf e}_q\), the meridional projection of \(T(k,M)\) is \(-\rho\Omega Y\), where
\begin{equation}
 Y=\frac{\cosh\eta\sin q}{b}\partial_r+
       \frac{\cos q}{c}\partial_\theta .
 \label{s6:alignedescape}
\end{equation}
By density and continuity, $Y\tau=0$ throughout the interior. Given $(r_0,\theta_0)$ and $R>r_0$, the axis limits of $q$ give latitudes $\theta_-<\theta_0<\theta_+$ where $Y^\theta$ points inward uniformly on $[r_0,R]$. The forward curve stays between them and reaches $R$ in finite time since $Y^r$ has a positive minimum on this rectangle. Letting $R\to\infty$, uniform decay fixes the constant along the curve to zero. This value extends to regular axes and horizons by continuity. For an exact vacuum the metric equation gives $R_{\mu\nu}=\Lambda g_{\mu\nu}$. The same transport applies to the limiting spin equation.
\end{proof}

For a vacuum of the form in Eq.~(\ref{s6:alignedcoframe}) with $F_\tau>0$ and $\Omega\not\equiv0$, the field equations imply the density hypothesis. The shift enters $V_i=E_a{}^\nu\partial_\nu e^a{}_i-\partial_i\log e$ ($i=r,\theta$) only through $\Omega E_a{}^t$ in $E_a{}^\Phi$. Its contraction with $\partial_\Phi e_i$ vanishes since this derivative is parallel to $\mathbf e_\phi$. The divergence of $V$ is therefore independent of the shift.

With $h^{ij}=\operatorname{diag}(b^{-2},c^{-2})$ and $\Omega_i=\partial_i\Omega$, the time slices have trace-free extrinsic curvature $K_{i\Phi}=\pm\rho^2\Omega_i/(2N)$. The curvature decomposition and Eq.~(\ref{s2:boundary}) give
\[
 \tau-\tau|_{\Omega\equiv0}
 =\frac{\rho^2}{2N^2}h^{ij}\Omega_i\Omega_j .
\]
Shift variation yields $\partial_i(eF_\tau\rho^2h^{ij}\partial_j\Omega/N^2)=0$. Evaluated on the given smooth solution, these coefficients define a uniformly elliptic divergence operator on each relatively compact subdomain. Unique continuation~\cite{alessandrini} then excludes an open zero set for $\Omega$ in the connected orbit interior.

\subsection{A smooth scalar interface on the fixed background}\label{s6:interface}

For the limiting spin equation, take the $(k,\Phi)$ pair of Eq.~(\ref{s5:thread}) at $r_+=\ell=1$, $a=1/4$. At $(2,\pi/2)$ the data $\beta=0$ give $X^r=-c/D$ and $X^\theta=-\Delta'/(2\Delta)$, both nonzero. Put $B_0(t)=e^{-1/t^2}$ for $t>0$ and $B_0(t)=0$ otherwise. In Eq.~(\ref{s5:threadflow}) choose $s_0(p)=B_0(2-p)$. With $u=p(r,\theta)-2$, $s=B_0(-u)$. The curve $u=0$ in \panelref{interface}{a} separates $\mathrm ds\ne0$ from $s=0$. Using the original labels, deform the pair on $u\ge0$ by
\begin{equation}
\begin{gathered}
e=R_{12}(\beta)B_{03}(\psi)e_{\rm th},\quad \psi=\mu=B_0(u),\\
 \omega=J_{23}\,\mathrm d\Phi+K_{01}\,\mathrm d\mu.
\end{gathered}
\end{equation}
Here $e_{\rm th}$ has diagonal meridional legs and $B_{03}(\psi)e_0=\cosh\psi\,e_0+\sinh\psi\,e_3$. The generators commute, preserving flatness and the lifts. First omit $K_{01}\,\mathrm d\mu$. All terms quadratic in $\partial_i\beta$ involve only $T^1{}_{12},T^2{}_{12}$ and cancel in Eq.~(\ref{s2:tau}). The scalar equation $\tau[e,\omega]=B_0(-u)$ has coefficient $2X^\theta/(bc)\ne0$ for $\beta_\theta$ at the initial point. The equatorial data therefore determine $\beta$ by smooth characteristics. Since the deformation vanishes to all orders at $u=0$, the interface remains a characteristic, and uniqueness gives the original solution on $u\le0$.

Restoring $K_{01}\,\mathrm d\mu$ changes $V^\sharp$ by a stationary axisymmetric vector tangent to the Killing orbits, since $K_{01}$ maps meridional vectors into the Killing plane. Its divergence vanishes, preserving the prescribed scalar. On $u\ge0$ the spin equation holds since $\mathrm ds=0$. Put $v=e^{-1}J_{23}e(k)$, $w=e^{-1}K_{01}e(k)$ and $C=\mathrm d\mu(w)$. Differentiating $e(k)=A(\cosh\psi\,e_0+\sinh\psi\,e_3)$ gives, in the splitting of $Q$ into the meridional plane and the line $[M]$,
\begin{equation}
\begin{gathered}
A_k=\begin{pmatrix}CI_2-w\otimes\mathrm d\mu&-v\\
 -(A/D)\mathrm d\psi&C\end{pmatrix},\\
 \det A_k=-(A/D)\,\mathrm d\psi(w)\,\mathrm d\mu(v).\label{s6:detinterface}
\end{gathered}
\end{equation}
Here $\operatorname{adj}(CI_2-w\otimes\mathrm d\mu)=w\otimes\mathrm d\mu$. At the equatorial interface $w=(A/b)\partial_r$, $v/\sinh\psi\to-(A/c)\partial_\theta$, $u_r=1$ and $u_\theta=-X^r/X^\theta\ne0$. From $u>0$, $\mathcal J=\det A_k/[B_0'(u)^2\sinh\psi]$ thus tends to $A^3u_ru_\theta/(Dbc)\ne0$. In \panelref{interface}{b}, $\mathcal J(0^+)\simeq-3.5661$. Thus $A_k$ is invertible just beyond the interface on $u>0$ but singular at $u=0$. These smooth data are nonanalytic, outside Theorem~\ref{s5:varyingseedtheorem}.

\subsection{Pointwise rank of the rotating reference}\label{s6:rank}

Wherever the scalar varies in Sec.~\ref{s6:interface}, the spin matrix loses rank. For the regular Kerr--AdS pair a different component of torsion prevents this loss. Write $\mathcal B(X,Y)$ for the contraction of Eq.~(\ref{s2:spincheck}) with $X,Y$. Projection $\Pi$ along $k,M$ onto the orbit space gives the rows acting on meridional covectors.

\begin{theorem}[meridional rank of the rotating reference]\label{s6:rankthm}
For the pair constructed in Theorem~\ref{s5:globalKerrcontrol}, the meridional spin matrix has rank two at every free orbit and at every nonpolar point of the future horizon. This holds for sufficiently small nonzero $|a|/\ell$ at fixed $r_+/\ell$ and in a neighborhood of $(r_+/\ell,a/\ell)=(1,1/4)$.
\end{theorem}
\begin{proof}
In Eq.~(\ref{s6:alignedcoframe}) take $q,\psi,\eta$ from Sec.~\ref{s5:globalcontrol}. Write $C=\cosh\eta$, $S=\sinh\eta$ and use $Y$ from Eq.~(\ref{s6:alignedescape}). For $j=r,\theta$ the relevant rows and trace component are
\begin{equation}
\begin{aligned}
 \Pi\mathcal B(k,M)&=-\rho\Omega Y,\\
 \Pi\mathcal B(M,\partial_j)&=\rho\psi_jY+V(M)\partial_j,\\
 V(M)&=\rho\left(\frac{\Omega S\sin q}{N}-Y\psi\right).
\end{aligned}\label{s6:rankrows}
\end{equation}
The second row follows by differentiating $e(M)=\rho\mathbf e_\phi$ using $\partial_\Phi\mathbf e_\phi=-\sin q\,\mathbf n-\cos q\,\mathbf e_q$. The meridional projections of $e^{-1}\mathbf n$ and $e^{-1}\mathbf e_q$ are $(C/b)\partial_r$ and $c^{-1}\partial_\theta$. All terms in $e[T(M,\partial_j)]$ other than the phase derivative point along $\mathbf e_\phi$. Contracting $E_a{}^\nu\partial_\nu e^a(M)$ gives the last line, since the density is independent of $\Phi$.

A meridional kernel covector $p$ satisfies $p(Y)=0$ because $\rho\Omega\ne0$. Hence $V(M)p_j=0$. To determine the sign of $V(M)$ define
\[
 d_\psi=\frac{N\psi'}{b\Omega}
       =\frac{\sqrt{\mathcal A}}{(r^2+a^2)\sqrt\delta}.
\]
Here $0<d_\psi<1$ on the free orbits, and $V(M)=\rho\Omega\sin q\,(S-d_\psi C)/N$. For $r\ge r_*(\theta)$ we have $S\le0$. On the inner branch $S>0$, so $S-d_\psi C<0$ is equivalent to
\begin{equation}
 |a|\sin\theta\,L_h < (r^2+a^2)\sqrt\delta,\qquad
 L_h=\sqrt\Delta\,C .\label{s6:rankbound}
\end{equation}
The minimum $r_*$ and the regular function $L_h$ on $r_+\le r\le r_*$ remain uniformly bounded as $a\to0$ by Theorem~\ref{s5:globalKerrcontrol}. The left side of Eq.~(\ref{s6:rankbound}) thus tends uniformly to zero while the right side is at least $r_+^2\sqrt\Xi$.

For the benchmark set $\ell=r_+=1$, $A=a^2=1/16$ and $v=\cos^2\theta$. Write $F_b=f_*\sin\theta$, $G_b=g_*\sin\theta$ and $J_b=j\cos\theta$ as in Appendix~\ref{app:radialcertificate}. Then
\[
\begin{aligned}
 f_*&=\sqrt{\frac{\Delta}{\delta}}
 \left(\frac1{\sqrt\Xi}+\frac{\Sigma}{\sqrt{\mathcal A}}\right),\\
 g_*&=\frac{\Delta'+2r\Delta/\Sigma}{2\Xi},\\
 j&=\frac{\sqrt\Xi\Sigma}{\sqrt{\mathcal A}}+
 \frac{-\delta+(1-v)A(\delta/\Sigma-1)}{\Xi}.
\end{aligned}
\]
The radial primitive gives $(f_* C)'=g_*'-6\Sigma/\Xi+j+2v j_v$. We have $j\ge-(1+A)/\Xi$ and $j_v\ge0$. In fact, $\mathcal A=\Xi(r^2+A)\Sigma+2mrA(1-v)$ gives $\partial_v(\Sigma/\sqrt{\mathcal A})\ge A/(2\sqrt{\mathcal A})$. The derivative of the second numerator in $j$ is
\[
 A\left[2-\frac{\delta}{\Sigma}
 -\frac{A(1-v)(\Sigma+\delta)}{\Sigma^2}\right]\ge A(1-2A)
\]
since $\Sigma\ge1$. Direct differentiation yields
\[
\begin{aligned}
 \Xi g_*'-6\Sigma
 &=1+A-6Av+\frac{r\Delta'+\Delta}{\Sigma}
                 -\frac{2r^2\Delta}{\Sigma^2},\\
 \Xi(f_*C)'&\ge\frac{r\Delta'-\Delta}{\Sigma}-6A>0.
\end{aligned}
\]
Indeed $r\Delta'-\Delta=3r^4+(1+A)r^2-A\ge3r^4+r^2$ and $\Sigma\le17r^2/16$. Appendix~\ref{app:radialcertificate} gives $\sqrt{1-1/r_*}<9/16$, so $r_*<256/175<3/2$. Since $C(r_*)=1$, monotonicity gives $f_* C\le f_*(r_*)$ for $r\le r_*$. Using $\mathcal A\ge\Xi\Sigma^2$ and $\delta\ge\sin^2\theta$ gives
\[
\begin{aligned}
 L_h&\le2\sqrt{\Delta(r_*)}<2\sqrt{\Delta(3/2)}
      =\frac{\sqrt{277}}4\\
    &<\frac{17}4\le\frac{(r^2+A)\sqrt\delta}{|a|\sin\theta}.
\end{aligned}
\]
At the poles Eq.~(\ref{s6:rankbound}) holds directly. Its strict margin persists for nearby parameters by compactness and continuity of the minimum and the primitive.

At the horizon use the ingoing radial vector $Z=\partial_r|_{v,\theta,\Phi_{\rm in}}$ of Sec.~\ref{s5:globalcontrol}, with $v$ again denoting advanced time. In the second row of Eq.~(\ref{s6:rankrows}) the coefficient $\psi'$ becomes
\[
 \psi'-H_t\Omega=-\frac{a}{r^2+a^2}
                         +\frac{a\Xi\Sigma}{\mathcal A}.
\]
On the inner branch,
\[
 \frac{S-d_\psi C}{N}
 =\frac{a^2\sin^2\theta\,L_h^2/[(r^2+a^2)^2\delta]-1}
 {(N/\sqrt\Delta)(\sqrt\Delta S+d_\psi L_h)} .
\]
The numerator remains negative by Eq.~(\ref{s6:rankbound}). As $\sqrt\Delta S\to L_h>0$, the denominator has a positive limit and $V(M)$ stays nonzero off the axis. Since $C/b=L_h/\sqrt\Sigma$, the rows extend to the horizon and again force $p=0$.
\end{proof}

For a formal stationary axisymmetric expansion about this rotating pair, use $\mathcal B\,\mathrm d\tau=0$ at nonzero coupling, dividing out $2\alpha$ first in a coupling expansion. The first potentially varying coefficient obeys the reference spin equation. Theorem~\ref{s6:rankthm} makes it constant. With decay at each order, induction gives a vanishing scalar series.

\subsection{Rigidity under small changes of torsion}\label{s6:stability}

Full rank off the axis gives no uniform estimate at the poles. Here uniform scalar decay is a separate hypothesis. Neither weak coupling nor metric closeness controls the torsion norm below. One spin row controls transport toward infinity over most of the exterior. A second is needed where the horizon meets the axis.

Fix a rotating reference of Theorem~\ref{s5:globalKerrcontrol} with $a\ne0$ and denote its spacetime torsion by $T_\star$. Identify the exteriors smoothly, preserving the generators $k,M$, the future horizon, both axes and the compactified end. Keep $k$ nonvanishing and use the reference spheroidal $r$. Choose $R_0$ sufficiently large and $r_1$ such that $\{r\ge r_1\}\subset\{R\ge R_0\}$. Write $\mathcal C$ for the compact spatial strip $r_+\le r\le r_1$ and $\mathcal U$ for $R\ge R_0$. Take component suprema in finite regular ingoing and polar atlases on $\mathcal C$ and compactified charts on $\mathcal U$, $z=\ell/R$. Common changes with bounded Jacobian and inverse yield equivalent norms.

\begin{theorem}[rigidity near a rotating pair]\label{s6:stabilitythm}
Let a smooth real stationary axisymmetric pair with flat metric-compatible connection be regular through the future horizon and both axes. Suppose its computed scalar obeys $\mathcal B\,\mathrm d\tau=0$ and decays uniformly at infinity. For each reference and choice of charts above, there exists $\varepsilon>0$ such that the bound
\begin{equation}
 \|T-T_\star\|_{C^0(\mathcal C)}
 +\|z(T-T_\star)\|_{C^0(\mathcal U)}<\varepsilon
 \label{s6:torsionnorm}
\end{equation}
implies $\tau=0$ throughout the exterior. An exact vacuum at $\alpha\ne0$ then satisfies $R_{\mu\nu}=\Lambda g_{\mu\nu}$.
\end{theorem}

\begin{proof}
By Sec.~\ref{s5:boundaryrank}, $zA_{k,\star}$ is bounded on $\mathcal U$ and its determinant tends uniformly to $\ell^3\Lambda^3/12\ne0$. Since $A_k$ depends linearly on torsion in the common charts, Eq.~(\ref{s6:torsionnorm}) preserves invertibility on the entire end for sufficiently large $R_0$ and small $\varepsilon$. Eq.~(\ref{s5:boundaryendom}) and decay then give $\tau=0$ on $\mathcal U$.

Put $\sigma=\sin\theta$ and use the ingoing radial vector $Z$ from the proof of Theorem~\ref{s6:rankthm}. Off the axes, define two fields on the orbit strip by
\begin{equation}
 U=-\frac{\operatorname{sgn}(a)}{\sigma}\,\Pi\mathcal B(k,M),
 \qquad W=\Pi\mathcal B(k,Z).
 \label{s6:stablefields}
\end{equation}
Both annihilate $\tau$. On either cap take $x_1=\sigma\cos\Phi_{\rm in}$, $x_2=\sigma\sin\Phi_{\rm in}$. Along $(x_1,x_2)=(\sigma,0)$, $M/\sigma=\partial_{x_2}$, and the $r,\sigma$ components are the $r,x_1$ components on that ray. By symmetry they determine the orbit fields. Thus these components extend continuously to the edge $\sigma=0$ of the strip. Their changes are bounded by a constant times $\|T-T_\star\|_{C^0(\mathcal C)}$, even at a horizon pole.

With the notation of Theorem~\ref{s6:rankthm}, Eq.~(\ref{s6:rankrows}) gives
\[
 U_\star=\frac{\rho|\Omega|}{\sigma}
  \left(\frac{C\sin q}{b}\partial_r
             +\frac{\cos q}{c}\partial_\theta\right).
\]
Here $C/b=L_h/\sqrt\Sigma$ is positive through the horizon. On any closed belt away from the axes, $U_\star^r$ therefore has a positive minimum on $\mathcal C$. At both axes, $U_\star^r=0$ and $U_\star^\sigma=|\Omega|>0$ since $\partial_\theta\sigma=\cos\theta$.

For the second field, $Z=\partial_r-H_t k-H_\Phi M$ in exterior coordinates. In the reference parallel frame, $\partial_t e=0$ gives $\mathcal B(k,\partial_r)^r=T^r{}_{tr}+V_t=E_a{}^\theta\partial_\theta e^a(k)+E_a{}^\Phi\partial_\Phi e^a(k)$. With $\psi_\theta=0$ this yields
\begin{equation}
\begin{aligned}
 W_\star^r={}&NS\left(\frac{q_\theta}{c}+\frac{\sin q}{\rho}\right)\\
 &+\Omega\rho\sin q\left(\frac{H_\Phi C}{b}
                              -\frac{\Omega S}{N}\right).
\end{aligned}\label{s6:cornerrow}
\end{equation}
Taking the polar limit first at fixed $r>r_+$ gives $2NS/\sqrt{r^2+a^2}$. The ingoing cap components are continuous, so we may take the horizon limit along the axis. Since $\sqrt\Delta S\to L_h$ on the inner branch, $W_\star^r\big|_{r_+,\theta_{\rm pole}} =\frac{2L_h(r_+,\theta_{\rm pole})}{r_+^2+a^2}>0$.
Consequently $U_\star,W_\star$ are independent in $(r,\sigma)$ at both corners.

Choose two caps $\sigma\le\sigma_0$ narrow enough that $U_\star^\sigma$ has a positive lower bound there. For some $d>0$, the absolute determinant of the two fields is bounded below by a positive constant on each cap rectangle $r_+\le r\le r_++d$, $\sigma\le\sigma_0$. On the intervening belt $\sigma\ge\sigma_0$ take the positive lower bound for $U_\star^r$. All three bounds persist, with possibly smaller constants, when $\varepsilon$ is sufficiently small.

On the belt, $U$ points inward at both angular edges and $U^r$ is bounded below by a positive constant. Each forward curve therefore reaches $r_1$ in finite time, carrying the same scalar value throughout. Hence $\tau=0$ on the belt. The two independent rows give $\mathrm d\tau=0$ in each cap rectangle, and continuity at its edge with the belt fixes the constant to zero. Elsewhere in the caps the lower bound on $U^\sigma$ ensures that each curve meets a rectangle, the belt or the outer end in finite time. Continuity extends the result to the axes and horizon. Eq.~(\ref{s2:mixed}) gives the metric conclusion.
\end{proof}

The same proof applies to the limiting spin equation. Theorem~\ref{s6:transporttheorem} allows large changes within the aligned family. Theorem~\ref{s6:stabilitythm} requires neither alignment nor circularity and imposes no derivative bound on the torsion difference. Uniform scalar decay is separate from the smallness bound in Eq.~(\ref{s6:torsionnorm}). The neighborhood may shrink as $a\to0$ since $U_\star^\sigma$ tends to zero on the axes.

\subsection{Determinant criteria and the spherical limit}\label{s5:smoothneighbour}

An alternative criterion covers the spherical limit. If the zero set of $\det A_k$ has empty interior, Eq.~(\ref{s5:boundaryendom}) forces $\mathrm d\tau$ to vanish on a dense set and hence everywhere. Identify exteriors smoothly in ingoing and polar charts, preserving the horizon and the nonvanishing generator $k$. In this subsection $r$ is the transported spherical areal radius, equal to $R$ near infinity. Define the normalized determinant $\mathcal N_k=12\det A_k/(\Lambda^3r^3)$ and require $\tau\to0$ uniformly. The spherical reference has $\mathcal N_0=1-\gamma x^3$, $x=r_h/r$, $\gamma=1+\ell^2/r_h^2$. For $0<x_-<\gamma^{-1/3}<x_+<1$, the bounds
\begin{equation}
\begin{gathered}
\sup|\mathcal N_k-\mathcal N_0|<\min(1-\gamma x_-^3,\gamma x_+^3-1),\\
 \sup_{[x_-,x_+]\times S^2}|\partial_x(\mathcal N_k-\mathcal N_0)|<3\gamma x_-^2
\end{gathered}
\end{equation}
fix opposite signs on the outer bands and a simple crossing on each ray.

More generally, let $\det A_{k,\star}$ be analytic on the connected exterior and through the horizon and poles, with normalized determinant $\mathcal N_\star\to1$ uniformly, as in the benchmark of Theorem~\ref{s5:globalKerrcontrol}. Choose $R_0$ with $\mathcal N_\star>1/2$ for $r>R_0$. Analyticity gives finite order at every zero on the compact spatial complement $\mathcal C_0$. Smooth nonvanishing normalization and chart changes preserve this property. A finite regular cover gives $N,\varepsilon>0$ such that on each chart one derivative of order $\le N$ has magnitude $>\varepsilon$. Then $\|\mathcal N_k-\mathcal N_\star\|_{C^N(\mathcal C_0)}<\varepsilon$ and $\sup_{r>R_0}|\mathcal N_k-\mathcal N_\star|<1/2$ preclude an open zero set. These determinant bounds give $\tau=0$ throughout the exterior and, for an exact vacuum at nonzero coupling, an Einstein metric.

\subsection{Asymptotic charges and the matched horizon area}\label{s6:physical}

Consider stationary variations through matched vacua at fixed $\alpha,\ell,G$ and asymptotic generators, with $zA_k$ continuous in the uniform norm near infinity. For $\alpha\ne0$, invertibility persists on a common outer end by Sec.~\ref{s5:boundaryrank}. Eq.~(\ref{s5:boundaryendom}) and decay give $\tau=0$ there for the entire family, hence $\delta\tau=0$. With $\epsilon_g$ the metric volume form, Eq.~(\ref{s2:boundary}) gives
\[
 L_F=L_{\rm EH}-\mathrm dC+
       \frac{\alpha\tau^2}{16\pi G}\epsilon_g,\qquad
 C=\frac{\iota_{V^\sharp}\epsilon_g}{8\pi G}.
\]
The quadratic term contributes neither charge nor symplectic current there. For fixed $\xi$, the shifts $-\iota_\xi C$ and $-\delta C$ cancel in $\delta Q_\xi-\iota_\xi\Theta$, including for variations of the flat connection~\cite{iyerwald}. With asymptotically locally AdS Einstein falloff, a fixed boundary metric and Einstein Dirichlet counterterms, the renormalized symplectic flux vanishes~\cite{papask}. In the same AdS normalization the charges agree with those of the Einstein metric on the collar.

For Theorem~\ref{s5:globalKerrcontrol}, nonrotating time and the \(2\pi\)-periodic azimuth give \(E=m/(G\Xi^2),\ J=aE,\ A_H=4\pi(r_+^2+a^2)/\Xi\)~\cite{gibbons}. Matching \(E,J,\ell\) fixes \(a=J/E\), \(m=GE\Xi^2\) and the outer root \(r_+\), hence \(A_H=A_K\). At the benchmark, \((GE/\ell,GJ/\ell^2,A_H/(4\pi\ell^2),\ell\Omega_H,\ell\kappa)=(272/225,68/225,17/15,8/17,32/17)\).

Now vary $\alpha$ about zero at fixed $G,\ell$. Suppose $h_1$ solves Eq.~(\ref{s5:source}) globally with the stated falloff and an integrable source. Let $E_1,J_1$ be its linearized Einstein charges in the fixed AdS frame and $A_1$ the metric variation of the area of the background bifurcation surface in a regular gauge. Interpreting these as derivatives along a family of black holes requires differentiable asymptotic data and a regular identification of horizon sections. At the bifurcation surface we require regularity only of the metric perturbation (Sec.~\ref{s6:lift}).

Hold $\chi=k+\Omega_H\partial_\Phi$ fixed. Integrating the Einstein variational identity~\cite{iyerwald,sorcewald} with source $\mathcal S_{\mu\nu}/(8\pi G)$ on a slice $\Sigma$ from that surface to infinity with future unit normal $n$ gives
\[
\begin{aligned}
 &8\pi G(E_1-\Omega_HJ_1)-\kappa A_1\\
 &\qquad=\int_\Sigma \mathcal S_{\mu\nu}n^\mu\chi^\nu\,\mathrm dV_\Sigma .
\end{aligned}
\]
Let $A_{K,1}$ be the Kerr--AdS area variation at the same $E_1,J_1$. Subtracting the first law~\cite{gibbons} gives
\begin{equation}
\begin{aligned}
&\kappa(A_1-A_{K,1})\\
 &\quad=-\int_\Sigma \big[q(s)n_\lambda\chi^\lambda\\
 &\qquad\qquad-n_\nu\chi^\lambda\bar P_\lambda{}^{i\nu}\partial_i s\big]\,\mathrm dV_\Sigma .
\end{aligned}
\end{equation}
The local data of Theorem~\ref{s5:varyingseedtheorem} alone predict no area shift. A general cut of the future horizon requires the full inner boundary term.

\section{Discussion and conclusions}\label{sec:conclusions}

At finite spin, Theorem~\ref{s5:varyingseedtheorem} allows independent choices of equatorial scalar value and slope. Figure~\ref{fig:response} shows that the slope can preserve $R=4\Lambda$ at one event while shifting $R_{\mu\nu}R^{\mu\nu}$. No change of Kerr--AdS parameters at fixed $\Lambda$ does this. The cancellation in $\delta R$ is isolated along the equator.

Theorems~\ref{s5:meridionalexclusion} and \ref{s5:boostexclusion} allow pointwise rank loss but exclude open regions of variation in two families. Figure~\ref{fig:polar} illustrates the failure of uniform decay for a rotated ZAMO profile. Both limiting threading pairs fail the trace test and encounter a stationary limit. Nonrotating time passes the lift test alone.

The smooth branch change in Fig.~\ref{fig:boost} gives a regular zero-scalar reference with the Kerr--AdS area at matched charges. For the nonzero spins of Theorem~\ref{s6:rankthm}, the spin matrix has full rank off the axis. Theorem~\ref{s6:stabilitythm} uses transport near the poles to extend rigidity to nearby pairs under Eq.~(\ref{s6:torsionnorm}) and uniform decay. At nonzero coupling the vacuum metric must then be Einstein. Its uniqueness remains open.

The corollary in Sec.~\ref{s5:boundaryrank} excludes matched continuation of either benchmark with analytic $\mathcal D$. A smooth varying exterior needs an open region of reduced rank separated from infinity by an Einstein collar. Figure~\ref{fig:interface} realizes an interface for the limiting spin equation on fixed Kerr--AdS. Global existence for the coupled equations outside the rigidity hypotheses remains open.

\backmatter
\begin{appendices}

\section{Verification of the field equations}\label{app:verification}

\subsection{Computational methods}

I computed the spin matrix from the coframe density and torsion in Eqs.~(\ref{s2:spin}) and (\ref{s2:spincheck}). I used characteristics at $\alpha=0$ and a spatial Taylor expansion at nonzero coupling.

I used Python 3.12.16, SymPy 1.14.0~\cite{sympy} and mpmath 1.3.0~\cite{mpmath}. With NumPy 2.3.5~\cite{numpy} and SciPy 1.17.0~\cite{scipy}, the DOP853 solver~\cite{hairer} used relative and absolute tolerances $10^{-13}$ and $10^{-14}$ and maximum angular step $0.012$.

I generated Figs.~\ref{fig:polar}--\ref{fig:interface} with Matplotlib 3.10.8 and the archived scripts~\cite{ahmadsoftware}. For Fig.~\ref{fig:boost}, I located each minimum by bracketing the zero of $P_r$ in the middle band of Appendix~\ref{app:radialcertificate} and integrated from $r_*$ by 32-point Gauss--Legendre quadrature. For Fig.~\ref{fig:interface}, I integrated Eq.~(\ref{s5:threadflow}) with DOP853, relative and absolute tolerances $10^{-12}$ and $10^{-14}$ and maximum step $0.01$. On the equator Eq.~(\ref{s6:detinterface}) gives $\mathcal J=-2A^5\Xi^2\cosh\psi/(b\Delta')$ after cancellation of the vanishing factors.

\subsection{Local and global checks}

Arbitrary coframe derivatives recovered all 64 momentum and 24 independent antisymmetric density components. Each contraction in Eq.~(\ref{s2:tau}) vanishes for the spherical reference. In spatially flat Friedmann--Lema\^itre--Robertson--Walker geometry, lapse and scale variations reproduced the diagonal equations off shell. Inhomogeneous variations reproduced the off-diagonal equations for timelike and spacelike scalar gradients.

Set $\ell=r_+=1$, $a=1/4$, $m=17/16$. At $t=0$ and $(r,\theta,\varphi)=(2,\pi/3,\pi/5)$ the two spin matrices agreed within $7\times10^{-61}$ in every component at 60-digit precision. The eight pairs were the rotation in Eq.~(\ref{s5:quad}) with $s=\operatorname{sech}^2 u$, $\theta_*=\pi/3$, $C=0$, both Carter sheets, the Cartesian pair with $\eta=r\sin\theta/7$, $\gamma=\theta/3+r/5$, both exceptional orientations and both signs in Eq.~(\ref{s5:constcontrol}) with $r_0=2$, $C=1$. A joint boost of the positive Carter sheet and its connection in the $01$ plane with rapidity $r\sin\theta/7+\cos\varphi/9+t/11$ preserved the spacetime matrix and scalar to the same precision.

For the ZAMO coframe with zero connection, direct torsion contraction in Eq.~(\ref{s2:tau}) reproduced Eq.~(\ref{s5:zamoscalar}) symbolically for general parameters and at three sample points. At the off-equatorial benchmark it gave
\[
\begin{aligned}
 s_Z&=\frac{110164350}{16974593},\\
 (u_\theta\partial_r-u_r\partial_\theta)s_Z
   &=-\frac{17936015891984\sqrt3}{70632758262591}.
\end{aligned}
\]

For a separate test of Eq.~(\ref{s5:quad}), keep $\ell^2s=\operatorname{sech}^2u$ and take $C(u)=u^2/7$, $\theta_*=\pi/2$. At $(r/\ell,\cos\theta)=(2,1/2),(3/2,4/5)$ the contractions agreed with $8635200/33605209$ and $1662000000/1782275089$ to within $10^{-52}$. The term containing $\partial_u\beta$ cancels in Eq.~(\ref{s5:localscalar}), so this residual measures the contraction alone. At $(r,\theta)=(2,\pi/2)$ both Carter sheets gave
\[
 s=\frac{762451}{132496},\qquad
 X_vs=-\frac{4456231565}{35110380032}.
\]
The horizon limit in Eq.~(\ref{s5:horizonresidue}) was $512/255$ for either orientation. In Eq.~(\ref{s5:constcontrol}), take $r_0=2$, $C(\theta)=4+\cos\theta/2$ and $\Phi=0.29$. At 54-digit precision both rapidity signs gave $|\ell^2\tau|<6\times10^{-54}$ at $(r,\theta)=(2.05,0.91),(2.2,1.17),(2.3,1.29)$.

For the Boyer--Lindquist profile $s_0(p)=p-1$ in Eq.~(\ref{s5:threadflow}), the samples $(p,\theta-\pi/2)=(1.97,-0.035),(2,0.021),(2.03,0.040)$ gave $\tau$ within $10^{-12}$ of $0.97,1,1.03$, respectively. Fourth-order centered differences used \mbox{$h=4\times10^{-4}$} for the coframe and density and $3h$ for the gradient of the reconstructed scalar. Each differentiation used the coordinate Jacobian at its own step. The maximum absolute spin residual over all six equations and three points was approximately \mbox{$3.63\times10^{-9}$}.

For each choice of time, direct contraction and the divergence identity independently reproduced the corresponding coefficient in Eq.~(\ref{s5:marked-exact}). For the Boyer--Lindquist profile with slope $\sigma_*$, $\delta R$ vanishes at the equatorial benchmark. Along the same profile its radial derivative there is $\frac{\mathrm d(\ell^4\delta R)}{\mathrm d(r/\ell)} =-\frac{4558619067931}{85606567578}$.

Symbolic differentiation of the rotating coframe and angular basis, keeping the rapidity and angular derivatives independent until imposing the phase, recovered Eqs.~(\ref{s6:rankrows}) and (\ref{s6:cornerrow}). At $\Phi=0.37$, the points $(r,\theta)=(1.08,0.55),(1.19,1.23),(1.60,0.86),(2.00,2.62)$ sample both boost signs and hemispheres. At 48-digit precision, reducing the fourth-order difference step from $10^{-4}$ to $2.5\times10^{-5}$ lowered the maximum $|\ell^2\tau|$ from $3.337\times10^{-12}$ to $1.304\times10^{-14}$. Appendix~\ref{app:radialcertificate} supplies the uniform bounds.

\subsection{Curvature and source at the benchmark}

For the first Boyer--Lindquist profile at \(r=2,\theta=\pi/2\), the independent nonzero components of the source in the orthonormal frame of Eq.~(\ref{s5:thread}) are
\begin{equation}
\begin{aligned}
\mathcal S_{00}&=\frac{7233269}{745472},&
 \mathcal S_{11}&=-\frac{629}{91},\\
 \mathcal S_{22}&=-\frac{481}{32},&
 \mathcal S_{33}&=-\frac{7348491}{745472},\\
 \mathcal S_{03}&=\frac{145\sqrt{257}}{8192},&
 \mathcal S_{12}&=-\frac{15}{8}.
\end{aligned}\label{app:sourcecomp}
\end{equation}
Changing the slope to $\sigma$ gives $\mathcal S_{ab}(\sigma)=q\eta_{ab}+\sigma[\mathcal S_{ab}(1)-q\eta_{ab}]$, with $q=-13/2$. Raising one index recovers both power traces in Sec.~\ref{s5:unitseed}.

At $P_0$, $\partial_x=-E_2$, $\partial_y=8E_1/\sqrt{257}$ and $\gamma^{yy}=257/64$. Since $v=v'=w=0$, the constraints give $(1+2\alpha)\gamma^{yy}(v'',w')=\alpha(\mathcal S_{xx},\mathcal S_{xy})$. With $u_\alpha=\alpha/(1+2\alpha)$ in these units,
\[
 v''=-\frac{416+546\sigma}{257}u_\alpha,\qquad
 w'=\frac{960\sigma}{257\sqrt{257}}u_\alpha .
\]
At $\sigma=1$ this gives $v''=-962u_\alpha/257$. Set $X=\sqrt{257}\,x$, $Y=y-2$ and $s_0=1+\sigma Y$. Differentiating Eq.~(\ref{s5:exact_transport}) along the equator yields
\[
 \partial_X\partial_Y(\tau_\alpha-\tau_0)|_{P_0}
 =80\sigma u_\alpha/1911 .
\]
For each combination of $\alpha=\pm10^{-3}$ and $\sigma=1,\sigma_*$, I solved the constraints and normal equations through total spatial degree three for the metric and angle. Direct contraction reproduced the mixed derivative. With $\varrho_0=|X|+|Y|$, exact arithmetic gave $s-\tau=O(\varrho_0^3)$. Substitution of $\tau$ gave $O(\varrho_0^2)$ in all six spin equations and all sixteen undivided coframe entries. These formal checks give no convergence radius.

For an independent linearized check take a radial Gaussian normal, $h_1=\partial h_1=0$ at the point and a symmetric source $S$. In the orthonormal frame $(t,x,y,\varphi)$, $x,y$ now refer to radial and polar directions.
Let $a,b\in\{t,y,\varphi\}$, $A,B\in\{t,\varphi\}$ and $H^{ij}_{ab}=\partial_i\partial_j h_{1ab}$. Derivatives along the Killing directions and Hessians with a normal metric index vanish. Choose $H^{yy}_{AB}=\eta_{AB}S_{xx}$ and $D_{ya}=D_{ay}=S_{xa}$. The intrinsic Einstein contribution is $I_{AB}=(\eta_{AB}\eta^{CD}H^{yy}_{CD}-H^{yy}_{AB})/2$. All other entries of \(H^{yy},D,I\) vanish. With \(W_{ab}=S_{ab}-I_{ab}\), the remaining derivatives are
\begin{equation}
\begin{aligned}
H^{xy}_{ab}&=2D_{ab}-\eta_{ab}D_{yy},\\
 H^{xx}_{ab}&=\eta_{ab}\eta^{cd}W_{cd}-2W_{ab}.
\end{aligned}
\end{equation}
Substitution in the linearized Ricci tensor gives $\delta(G+\Lambda g)[h_1]=S$ in all ten components. For $S=\mathcal S(1)$ this yields $\ell^4\delta R=120859/2912$.

\section{Boundary data at fixed coframe}\label{app:weakcontrol}
\setcounter{equation}{0}

The leading coframe and a zero scalar alone do not determine the asymptotic spin constraint. To see this, fix the massless Cartesian coframe of Eq.~(\ref{s3:ks}) with $R=|\vec X|>0$, $H=-R^2/(2\ell^2)$ and time generator $k=\partial_t$. Let $G$ generate a boost along the third axis, with $G^0{}_3=G^3{}_0=1$ its only nonzero entries. Consider
\begin{equation}
\begin{gathered}
\omega=G\,\mathrm d\beta,\qquad \beta=b\log(1+h),\\
 h=(R/\ell)^3\sin^2\Theta,\qquad b\in\mathbb R.
\end{gathered}
\end{equation}
The connection is flat, stationary and axisymmetric. It is analytic at both poles because \(h=R[(X^1)^2+(X^2)^2]/\ell^3\). Put \(c=\cos\Theta\), \(\vec n=\vec X/R\), \(\vec z=(0,0,1)\) and \(\vec t=\vec z-c\vec n\). Converting Eq.~(\ref{s3:spinrows}) to frame indices gives $E_0{}^\mu E_3{}^\nu\mathcal B_{\mu\nu}{}^j=wc n^j+ut^j$ for the reference, where $w=\Lambda R/3$ and $u=\Lambda R/2$. Off the axis this row annihilates $\nabla h=\frac{h}{R}\left(3\vec n-\frac{2c\,\vec t}{1-c^2}\right)$
since $|\vec t|^2=1-c^2$ and $3w=2u$. The trace change is linear in $\mathrm d\beta$. Antisymmetry cancels the Hessian in its divergence, leaving a multiple of the reference row $\mathcal B_{03}{}^j\partial_j\beta=0$ by Eq.~(\ref{s2:spin}). Thus Eq.~(\ref{s2:boundary}) gives $s=0$ everywhere, including the poles by continuity.

The spatial part of $EGe(k)$ is $\vec w_G=(1-H)\vec z-Hc\vec n$. Contracting the change in torsion gives
\[
\begin{aligned}
 A_k-A_{k,\rm ref}&=vI-\vec w_G\otimes\mathrm d\beta,\\
 v=\mathrm d\beta(\vec w_G)&=\frac{b(1-4H)ch}{R(1+h)} .
\end{aligned}
\]
At fixed nonpolar latitude, writing $q_0=bc$ gives
\begin{equation}
 \lim_{R\to\infty}\ell^6R^{-3}\det A_k=\tfrac32(1-q_0)(2q_0-\tfrac32).
\end{equation}
The last factor is the limit of the scaled azimuthal eigenvalue $\ell^2(u+v)/R$. For any ray $c=c_0$ with $0<|c_0|<1$, the choice $b=3/(4c_0)$ makes the determinant limit zero there. Both poles retain the reference value because $\mathrm d\beta=0$ on the axis. For the reference pair, the map $(t_{\rm s},\Phi)\mapsto(-t_{\rm s},-\Phi)$ in static coordinates preserves the coframe orientation. With $k$ held fixed, the pullback sends $A_k$ to a conjugate of $-A_k$ on the three-dimensional quotient, giving $R^{-3}\det A_k=-\Lambda^3/12$.

\section{Bounds for the rotating reference}\label{app:radialcertificate}
\setcounter{equation}{0}

Theorems~\ref{s5:globalKerrcontrol} and \ref{s6:rankthm} use a uniform bound on the location of the radial minimum at $r_+=\ell=1$, $a=1/4$. With $u=1/r=1-x^2$ and $v=\cos^2\theta$, the closed square $0\le x,v\le1$ includes the horizon and the limit at infinity. Put $p=u^2$, $A=a^2$, $\delta=1-Av$ and $\mathcal A=(r^2+A)^2\delta-A\Delta(1-v)$. With $F_b=\sin\theta\,f_*$, $G_b=\sin\theta\,g_*$ and $J_b=\cos\theta\,j$, the rescaled radial derivative of the primitive is
\begin{equation}
 L=xu^2P_r=xu^2\{\partial_r(g_*-f_*)-6\Sigma/\Xi+j+2vj_v\}.
\end{equation}
Define \(D=u^4\Delta/(1-u)=1+u+(2+A)p-Apu\), \(S=u^2\Sigma=1+Apv\), \(B=u^4\mathcal A=\Xi(1+Ap)S+2mApu(1-v)\), \(d=(1-u)D\), \(t=\sqrt{D/\delta}\), \(b_0=\sqrt B\), \(k_0=\sqrt\Xi\). The scaled densities \(g=u^3g_*\), \(f=u^2 f_*/x\) and \(j\) are
\begin{equation}
\begin{aligned}
g&=[4+2(1+A)p-2mpu+2d/S]/(2\Xi),\\
 f&=t(1/k_0+S/b_0),\\
 j&=k_0S/b_0+[-\delta+(1-v)A(\delta p/S-1)]/\Xi.
\end{aligned}
\end{equation}
These expressions have positive denominators throughout the closed square. Using $\partial_r=-p\partial_u$ and extending to the endpoints by continuity gives
\begin{equation}
\begin{aligned}
L&=x[3g-ug_u-6S/\Xi+p(j+2vj_v)]\\
  &\quad-2x^2uf-pf/2+x^2pf_u.
\end{aligned}
\end{equation}
The required derivatives are
\begin{equation}
\begin{aligned}
g_u&=\frac{4(1+A)u-6mp+2(d_u-dS_u/S)/S}{2\Xi},\\
 f_u&=fD_u/(2D)+t[S_u-SB_u/(2B)]/b_0,\\
 j_v&=k_0[S_v-SB_v/(2B)]/b_0\\
 &\quad+\big[A-A(\delta p/S-1)\\
 &\qquad+(1-v)Ap(-A/S-\delta S_v/S^2)\big]/\Xi.
\end{aligned}
\end{equation}
Here \(d_u=(1-u)D_u-D\), \(D_u=1+2(2+A)u-3Ap\), \(S_u=2Auv\), \(S_v=Ap\), \(B_u=\Xi[2AuS+(1+Ap)S_u]+6mAp(1-v)\) and \(B_v=\Xi(1+Ap)S_v-2mApu\).

Each grid covers the $(x,v)$ square with equal closed rectangles. All operations use intervals rounded outward to multiples of $1/Q$, $Q=2^{64}$. Multiplication uses the extrema of the four endpoint products, division uses reciprocal multiplication, and the bounds on $\sqrt{n/Q}$ are the floor and ceiling of $\sqrt{nQ}$ divided by $Q$. In the middle band, derivative intervals follow from $x'=1$, $v'=0$, the product rule, $(1/y)'=-y'(1/y)^2$ and $(\sqrt y)'=y'/(2\sqrt y)$. Products associate from the left, in particular $(((2x)x)u)f$ and $(-y'w)w$ with $w=1/y$.

For each rectangle, overbars and underbars denote the upper and lower interval endpoints. Let $U_1$ be the largest $Q\,\overline L$ on $x\le3/8$, $L_2$ the smallest $Q\,\underline{L_x}$ on $3/8\le x\le9/16$, and $L_3$ the smallest $Q\,\underline L$ on $x\ge9/16$. The resulting integer bounds are
\begin{equation}
\begin{gathered}
\begin{array}{c|r}
  \text{Grid and bound}&\text{Numerator}\\ \hline
  256\times8:\ U_1 &-3103987635399780019\\
  L_2 &59167088052916309047\\
  L_3 &5142472718027263594\\ \hline
  1024\times16:\ U_1 &-4047216671901808012\\
  L_2 &66477814996941317507\\
  L_3 &6462904077773953931
 \end{array}
\end{gathered}
\end{equation}
The coarse grid has $768$, $384$ and $896$ rectangles in the three bands, respectively. Independent differentiation of the unscaled trace densities at $(x,v)=(1/4,2/7),(1/2,5/9),(3/4,1/3)$ gave values within the corresponding intervals. At every latitude $L$ changes sign exactly once and $L_x>0$ at the zero. Since $xu^2>0$ and $\mathrm dx/\mathrm dr>0$ in the interior, the primitive has a unique nondegenerate radial minimum with $3/8<\sqrt{1-1/r_*}<9/16$.

\end{appendices}

\phantomsection\pdfbookmark[1]{Statements and Declarations}{declstart}

\section*{Statements and Declarations}

\noindent\textbf{Funding.} The author received no specific funding for this work.

\noindent\textbf{Competing interests.} The author declares no competing financial or non-financial interests.

\noindent\textbf{Author contributions.} Mushtaq Ahmad defined the research problem, selected the quadratic model and directed the study of local curvature and global regularity.

\noindent\textbf{Data availability.} The article reports the principal benchmark inputs, curvature coefficients, sample residuals and interval bounds. No observational data were used.

\noindent\textbf{Code availability.} The verification and plotting scripts, settings and reference outputs (v1.0.0) are available on Zenodo under the MIT License at \mbox{\url{https://doi.org/10.5281/zenodo.25391623}}.

\noindent\textbf{Use of artificial intelligence.} The author used OpenAI's ChatGPT and Codex to draft and revise the manuscript. The author takes responsibility for its content.

\phantomsection\pdfbookmark[1]{References}{bibstart}

\end{document}